\documentclass[a4paper,dvipsnames,10pt]{article}
\input{topmatter}

\def\nn{\nonumber}

\def\bM{\begin{matrix}}
\def\eM{\end{matrix}}
\newcommand{\bpm}{\begin{pmatrix}}
\newcommand{\epm}{\end{pmatrix}}
\newcommand{\bsm}{\begin{smallmatrix}}
\newcommand{\esm}{\end{smallmatrix}}
\newcommand{\bspm}{\left(\begin{smallmatrix}}
\newcommand{\espm}{\end{smallmatrix}\right)}
\newcommand{\beq}{\begin{equation}}
\newcommand{\eeq}{\end{equation}}
\def\bar{\overline}

\def\hat{\widehat}

\def\^{\wedge}

\def\sl{\mathfrak{sl}}

\def\sp{\mathfrak{sp}}

\def\cN{{\mathcal N}}

\def\cS{{\mathcal S}}

\def\eg{\emph{e.g.}}

\usepackage{tikz}
\usetikzlibrary{arrows,shapes.arrows,decorations.markings}
     \tikzset{>=triangle 90}
     \tikzstyle{bbc}=[draw,circle,fill=black,scale=.75]
     \tikzstyle{rc}=[circle,fill=red,scale=.6]
     \tikzstyle{wc}=[draw,circle,scale=.75]

\def\bar{\overline}

\def\hat{\widehat}

\def\dim{{\rm dim}}

\def\gf{\mathfrak{g}}

\def\cI{{\mathcal I}}

\def\cN{{\mathcal N}}

\def\cS{{\mathcal S}}

\def\beq{\begin{equation}}
\def\eeq{\end{equation}}
\def\nn{\nonumber}
\newcommand{\bpmat}{\begin{pmatrix}}
\newcommand{\epmat}{\end{pmatrix}}
\newcommand{\bsmat}{\begin{smallmatrix}}
\newcommand{\esmat}{\end{smallmatrix}}
\newfloatcommand{capbtabbox}{table}[][\FBwidth]

\title{Eta quotients and modular properties of Argyres--Douglas Schur indices}

\author[a]{Harshal Kulkarni,}
\author[b,c]{Palash Singh,}
\author[a,d]{Christopher Beem}

\affiliation[a]{Mathematical Institute, University of Oxford\\Andrew Wiles Building, Woodstock Road, Oxford, OX2 6GG, United Kingdom}
\affiliation[b]{Dipartimento di Fisica, Università di Milano--Bicocca, Piazza della Scienza 3, I-20126 Milano, Italy}
\affiliation[c]{INFN, Sezione di Milano--Bicocca, Piazza della Scienza 3, I-20126 Milano, Italy}
\affiliation[d]{School of Natural Sciences, Institute for Advanced Study\\
Einstein Drive, Princeton, NJ 08540, United States of America}
\abstract{We study modular properties of the unflavoured Schur indices of isolated class I Argyres--Douglas SCFTs $D_u(\gf)$ as well as the Witten-anomalous family $D_u(\mathfrak{sp}_{2N}^{\rm anom})$. These can all be expressed as ratios of Dedekind eta functions that are invariant, up to phases, under the action of specific congruence subgroups of the modular group. This leads to immediate upper bounds for the orders of the minimal modular linear differential equations satisfied by the Schur indices, or equivalently, the dimensions of the cyclic modular representations generated by the Schur indices. We conjecture explicit arithmetic formulae for these orders. In particular, we conjecture that the modular orbit bound is saturated for $\gf$ of rank greater than two, while systematic reductions occur at lower rank. We provide evidence for these conjectures and explicitly construct the relevant modular linear differential equations in a range of examples.}

\begin{document}
\maketitle
\flushbottom

\section{Introduction}

The Schur index \cite{Gadde:2011ik,Gadde:2011uv} of a four-dimensional $\cN=2$ superconformal field theory (SCFT) counts protected local operators that form the associated vertex operator algebra (VOA) of that theory \cite{Beem:2013sza}. The identification of the Schur index with a VOA vacuum character provides a useful framework for understanding its modular properties. This perspective has been used to constrain candidate SCFT data and to develop a classification programme \cite{Beem:2017ooy,Kaidi:2022sng}, as well as to investigate the high-temperature behaviour of the index \cite{ArabiArdehali:2023bpq,Pan:2024bne}. In many examples, the modular properties of the index can be understood directly from closed-form expressions involving certain quasimodular and elliptic functions (see, \eg, \cite{Beem:2021zvt,Pan:2021mrw,Guo:2023mkn,Pan:2025vyu,Li:2026bch,Maruyoshi:2026tdd}).

The VOAs arising under the SCFT/VOA correspondence are conjecturally quasi-lisse. For quasi-lisse VOAs, the vacuum character satisfies a finite-order monic modular linear differential equation (MLDE), whose solutions furnish a finite-dimensional representation of the modular group \cite{Arakawa:2016hkg,Beem:2017ooy}. Consequently, the modular transforms of the Schur index span a finite-dimensional vector space which carries the (cyclic) representation generated by the index. The existence of a monic MLDE does not, however, determine the dimension of this representation. Rather, its dimension is identified with the lowest order of an MLDE satisfied by the Schur index, which could be non-monic. Closed-form expressions for the index therefore provide a concrete starting point for analysing the modular orbit using known properties of the constituent special functions.

In this work, we pursue this approach for a family of isolated class I Argyres--Douglas theories labelled by a semisimple Lie algebra $\gf$ and a positive integer $u$, comprising both the non-anomalous $D_u(\gf)$ theories and the $D_u(\mathfrak{sp}_{2N}^{\rm anom})$ theories carrying a global Witten anomaly. These theories are associated to Hitchin systems on $\mathbb{P}^1$ with one maximal regular puncture and one irregular singularity, with an additional outer-automorphism twist line connecting them in the case of non-simply laced $\gf$.

The associated VOAs of the relevant $D_u(\gf)$ theories are boundary admissible affine vertex algebras \cite{Xie:2016evu,Song:2017oew}, while those associated with $D_u(\mathfrak{sp}_{2N}^{\rm anom})$ are instead finite extensions of affine vertex algebras at non-boundary admissible levels \cite{Beem:2026peg}. For the latter, the full VOA is believed to admit a realisation as the Drinfel'd--Sokolov reduction of another principal boundary admissible level affine vertex algebra. Boundary admissibility thus provides a common starting point for the character analysis of both families.

Boundary admissibility is a recurring feature of affine Kac--Moody VOAs arising from unitary four-dimensional theories \cite{ArabiArdehali:2025fad, Beem:2026lkq, Kulkarni:2026qsk}. The significance of boundary admissibility here is the simplification of the corresponding character formulae, which admit product expressions in terms of Dedekind eta and Jacobi theta functions \cite{kac2016remark} (see also \cite{Song:2017oew}). For the non-anomalous family, the unflavoured vacuum character reduces directly to a quotient of Dedekind eta functions. For the anomalous family, we show that the character obtained from the proposed Drinfel'd--Sokolov realisation likewise simplifies to a Dedekind eta quotient. This simplification is specific to the reduction considered here, providing suggestive evidence for a connection between Schur indices of generalised Argyres--Douglas SCFTs with maximal punctures and eta quotients.\footnote{For closed-form expressions and modular properties of Schur indices of non-isolated class I Argyres--Douglas theories, see \cite{Singh:2027xxx}.} More explicitly, the unflavoured Schur indices of these two families take the form\footnote{Throughout this work, we take the Schur index to include the vacuum energy factor $\mathcal I=q^{c_{4d}/2}(1+\cdots)$.}
\begin{equation}
    \begin{split}
        \mathcal I_{D_u(\gf)}(q) = \left( \frac{\eta(u\tau)}{\eta(\tau)} \right)^{{\rm dim}\,\gf} \quad,\quad \cI_{D_u(\mathfrak{sp}_{2N}^{\rm anom})}(q) = \left( \frac{\eta(u\tau)}{\eta(\tau)} \right)^{N(2N+1)} \left( \frac{\eta(u\tau)}{\eta(u\tau/2)} \right)^{2N}~,
    \end{split}
\end{equation}
where $q=e^{2\pi i\tau}$ with ${\rm Im}\,\tau>0$. These expressions allow us to compute the modular images of the Schur indices explicitly and hence study the modular orbit, complementary to constructing the associated MLDEs.

We show that these Schur indices are invariant, up to an overall $\tau$-independent phase, under the following subgroups $H(u)$ of their respective modular groups $G$,
\begin{equation}\label{eq:subgroups}
    G =
    \begin{cases}
        {\rm SL}(2,\mathbb Z) &,\; D_u(\gf) \\
        \Gamma^0(2) &,\; D_u(\mathfrak{sp}_{2N}^{\rm anom}) 
    \end{cases} \;\;,\quad
    H(u) =
    \begin{cases}
        \Gamma_0(u) &,\; D_u(\gf) \\
        \Gamma_0(u)\cap\Gamma^0(2) &,\; D_u(\mathfrak{sp}_{2N}^{\rm anom})
    \end{cases}~.
\end{equation}
A choice of coset representatives therefore gives a finite collection of modular images spanning the cyclic modular representation. These images need not be linearly independent, so their number provides an upper bound on the dimension of the representation, or equivalently the order of the {\it minimal} MLDE satisfied by the Schur index,
\begin{equation}
    {\rm Ord(MLDE)} \leqslant [G:H(u)] = u\prod_{p|u}\left(1+\frac{1}{p}\right)~,
\end{equation}
where the product runs over distinct prime divisors of $u$. A striking feature is that it depends only on $u$ and is independent of the underlying flavour symmetry. Determining the minimal MLDE order therefore reduces to the problem of identifying any linear relations among this finite set of modular images.

The primary results are the Conjectures \ref{conj1} and \ref{conj2} for the dimension of the cyclic modular representation for both prime and composite values of $u$. For flavour algebras $\gf$ of rank greater than two, we conjecture that the modular images are linearly independent and hence the above bound is saturated. At ranks one and two, non-trivial relations may reduce the dimension with the reduction governed by the prime factorisation of $u$. These conjectures are supported by extensive computations: for the non-anomalous family, we have verified Conjecture \ref{conj1} for admissible $u<100$ and ${\rm dim}\gf\leqslant3000$, while for the anomalous family we have verified Conjecture \ref{conj2} for $u<100$ and $N\leqslant50$. We present the explicit analyses for several examples with $u=2,3,4,5$ exhibiting the linear relations leading to the reduction in dimension of the cyclic modular representation at low rank and construct the corresponding MLDEs.

The rank independence of the upper bound also allows us to distinguish the minimal MLDE order from the nilpotency index $\mathfrak{n}$ of the stress tensor in the Zhu $C_2$ algebra of the associated VOA. The latter has been conjectured to satisfy $\mathfrak r\leqslant \mathfrak n-1$, where $\mathfrak{r}$ is the rank of the Coulomb branch \cite{Deb:2025cqr}. For fixed $u$, the minimal MLDE order remains bounded while the rank can grow without bound. We make this separation explicit for $D_2(\mathfrak{sl}_N)$ theories with odd $N\geqslant3$, for which we show that $\mathfrak n=\mathfrak{r}+1$, saturating the conjectured bound. Since the minimal MLDE order is bounded above by three, the nilpotency index exceeds it for all odd $N\geqslant7$. This provides an interesting infinite family of 4d SCFTs in which the nilpotency index $\mathfrak n$ is larger than the minimal MLDE order, demonstrating that the latter does not measure the stress tensor nilpotency index. We expect that this observation extends to the $D_u(\gf)$ and the $D_u(\sp_{2N}^{\textrm{anom}})$ families of Argyres--Douglas SCFTs as well.

The organisation of the paper is as follows. In Section \ref{sec:ADtheories} we review the isolated class I Argyres–Douglas theories considered here and their associated vertex algebras. In Section \ref{sec:Schureta} we obtain the eta-quotient expressions for their Schur indices and determine the congruence subgroups under which they are invariant up to a phase. In Section \ref{sec:Moduntwisted} we analyse the resulting cyclic modular representations, derive upper bounds on the minimal MLDE order, and formulate conjectures for their exact values, supported by extensive computations and explicit examples. Appendix \ref{app_A:modfns} reviews relevant background material on modular forms and MLDEs. Appendix \ref{app:nilpotency} presents the computation of the stress tensor nilpotency index for the class I $D_2(\mathfrak{sl}_N)$ Argyres--Douglas SCFTs.
\section{Argyres--Douglas SCFTs and their associated vertex algebras} \label{sec:ADtheories}

In this section, we review the families of 4d $\mathcal{N} = 2$ Argyres--Douglas SCFTs discussed in this paper. These can be constructed as infrared limits of compactifications of 6d $\mathcal N=(2,0)$ SCFTs on a twice-punctured Riemann sphere, possibly with outer automorphism twists. The associated Hitchin system carries an irregular singularity at one puncture and a (maximal) regular singularity at the other \cite{Xie:2012hs,Wang:2015mra}. We consider class I irregular singularities together with a maximal regular puncture. In the families studied here, the irregular singularity does not contribute any mass parameters. We further restrict to isolated theories, namely those admitting no $\mathcal N=2$ preserving exactly marginal deformations.

Within this class, we distinguish two families according to whether the 4d SCFT has a global Witten anomaly,
\begin{equation} \label{eq:ADtheories}
    \mathcal{T} = \begin{cases}
        D_u(\gf) \qquad \qquad \text{with} \qquad \gf = \mathfrak{sl}_N, \mathfrak{so}_N, \mathfrak{sp}_{2N}, \mathfrak{g}_2, \mathfrak{f}_4, \mathfrak{e}_6, \mathfrak{e}_7, \mathfrak{e}_8 ~, \\ D_u(\mathfrak{sp}_{2N}^{\rm anom}) ~.
    \end{cases}
\end{equation}
Among the theories considered here, only those arising from the twisted $\mathfrak a_{2N}$ construction have a global Witten anomaly; these are denoted by $D_u(\mathfrak{sp}_{2N}^{\rm anom})$. The Lie algebra appearing in $D_u(\gf)$ specifies the flavour symmetry algebra, while the parameter $u$ parameterises the irregular singularity and determines the flavour level. Its allowed values depend on the family \cite{Xie:2016evu, Xie:2019yds, Wang:2018gvb}. In particular, for the family $D_u(\gf)$, they belong to the set
\begin{equation}\label{eq:urange1}
    U_{D_u(\gf)} = \begin{cases}
        u \in \mathbb{Z}_{\geqslant 1} \qquad &\text{and} \qquad (u,h^\vee_\gf) = 1, \qquad \text{for} \ \ \gf \ \ \text{simply laced} ~, \\
        u \in 2 \mathbb{Z}_{\geqslant 0} +1 \qquad &\text{and} \qquad (u,h^\vee_\gf) = 1, \qquad \text{for} \ \ \gf = \mathfrak{so}_{2N+1}, \mathfrak{sp}_{2N}, \mathfrak{f}_4 ~, \\ 
        u \in \mathbb{Z}_{\geqslant 1} \text{ with } 3\nmid u  \qquad &\text{and} \qquad (u,h^\vee_\gf) = 1, \qquad \text{for} \ \ \gf = \mathfrak{g}_2 ~.
    \end{cases} 
\end{equation}
Meanwhile for the anomalous family $D_u(\mathfrak{sp}_{2N}^{\rm anom})$, the allowed values for $u$ are
\begin{equation}\label{eq:urange2}
    U_{D_u(\sp_{2N}^{\rm anom})} = \{u \in 2 \mathbb{Z}_{\geqslant 0} + 1 \qquad \text{and} \qquad (u, 2N+1)=1 \} ~,
\end{equation}
where $h_\gf$ and $h^\vee_\gf$ denote the Coxeter and the dual Coxeter numbers of $\gf$, respectively.

In terms of these, the flavour levels associated to these theories can be expressed as \cite{Xie:2016evu, Xie:2019yds, Wang:2018gvb},
\begin{equation} \label{eq:flavleveltheories}
    k_\gf = -\frac{k_{4d}^{\mathcal{T}}}{
    2} = \begin{cases}
        -h^\vee_\gf + \frac{h^\vee_\gf}{u} \qquad &\text{with} \qquad u \in U_{D_u(\gf)} ~, \\
        -h^\vee_{\sp_{2N}} + \frac{2 N+1}{2u} \qquad &\text{with} \qquad u \in U_{D_u(\sp_{2N}^{\rm anom})} ~.
    \end{cases}
\end{equation}
Here, $k_{\gf}$ is the level of the affine Kac--Moody subalgebra of the associated VOA $\mathbb{V}[\mathcal{T}]$ \cite{Beem:2013sza}. Note that all these flavour levels are {\it admissible} in the Kac--Wakimoto sense \cite{kac2016remark}. Recall that an affine Kac--Moody level is admissible if it satisfies one of the following conditions,
\begin{equation}
\begin{split}
    &k = - h^\vee_{\gf} + \frac{p}{u}~,\qquad  \ \ \textrm{with} \ \ p,u \in \mathbb{Z}_{\geqslant 1}, \ \ (p,u) = 1, \ \ (r^\vee, u) = 1 \ \ \textrm{and} \ \ p \geqslant h^\vee_{\gf} ~, \\
    &k = - h^\vee_{\gf} + \frac{p}{r^\vee u}~, \qquad \ \ \textrm{with} \ \ p,u \in \mathbb{Z}_{\geqslant 1}, \ \ (p,r^\vee u) = 1, \ \ r^\vee > 1 \ \ \textrm{and} \ \ p \geqslant h_{\gf} ~.
\end{split} 
\end{equation}
Here, $r^\vee$ is the lacing number of $\gf$. In the former case, the level is said to be \textit{principal admissible}, whereas in the latter case it is said to be \textit{coprincipal admissible}. A principal admissible level is said to be {\it principal boundary admissible} when $p = h^\vee_\gf$, so that
\begin{equation}
    k = -h^\vee_\gf + \frac{h^\vee_\gf}{u}, \qquad \text{with} \ \ (h^\vee_\gf, u) = 1 \ \ \text{and} \ \ (r^\vee,u)=1~,
\end{equation}
with $u \in \mathbb{Z}_{\geqslant 1}$. In the rest of the paper, we will use \textit{boundary admissible} and \textit{principal boundary admissible} interchangeably. We restrict to theories with $u$ as in \eqref{eq:urange1} and \eqref{eq:urange2}. These restrictions correspond to the absence of $\cN=2$ preserving exactly marginal couplings in four dimensions \cite{Wang:2015mra,Wang:2018gvb,Beem:2023ofp}.

The central charges of these theories were also found to satisfy the Sugawara relation. This motivated the conjecture that their associated vertex algebras $\mathbb{V}[\mathcal{T}]$ are precisely the affine Kac--Moody algebras $V_{k_\gf}(\gf)$ \cite{Xie:2016evu, Xie:2019yds, Wang:2018gvb}. It is worth emphasising that generally, (non-trivial) finite extensions by modules of affine Kac--Moody algebras do \textit{not} affect the central charge $c_{4d}$ of the putative four-dimensional theory. Consequently, the agreement of the central charge alone does not distinguish the conjectured identification from possible finite extensions. However, the case of isolated class I $D_u(\gf)$ theories is an important specialisation as the level $k_\gf$ is boundary-admissible. With the stress tensor of the VOA $\mathbb{V}[D_u(\gf)]$ being the Segal--Sugawara stress tensor of $V_{k_\gf}(\gf)$ \cite{Beem:2018duj}, and assuming that the VOA $\mathbb{V}[D_u(\gf)]$ is of \textit{CFT type}, it follows that $\mathbb{V}[D_u(\gf)]$ decomposes into a direct sum of simple, ordinary modules of $V_{k_\gf}(\gf)$ \cite{Arakawa:2021ogm}. Boundary admissibility further implies that the vacuum module is the only such simple module, thereby precluding non-trivial finite extensions of $V_{k_\gf}(\gf)$.  

On the other hand, the $D_u(\sp_{2N}^{\rm anom})$ theory has been proposed to be realised by nilpotent Higgsing of $D_u(\sp_{2N+u-1})$ with respect to the nilpotent orbit $f = [u-1,1^{2N}]$ \cite{Xie:2019yds, Beem:2026peg}. The corresponding operation on the associated vertex algebras is quantum Drinfel'd--Sokolov reduction \cite{Beem:2014rza}. Consequently, it was argued that the associated vertex algebra of the $D_u(\sp_{2N}^{\rm anom})$ Argyres--Douglas SCFT is not given by an affine Kac--Moody algebra, but a finite extension thereof \cite{Beem:2026peg}\footnote{For reasons of uniformity of notation, we refer to these theories as $D_u(\sp_{2N}^{\rm anom})$ instead of the notation AD$(\mathfrak{c}_N^{\rm anom},m)$ used in \cite{Beem:2026peg}, with $u = 3+2m$. Furthermore, it is understood that these theories do not have exactly marginal couplings and are ``class I''.}. Accordingly, we take the associated vertex algebras of the theories $\mathcal{T}$ to be
\begin{equation}\label{eq:VOAstheories}
    \mathbb{V}[\mathcal{T}] = \begin{cases}
        V_{k_\gf}(\gf)  \qquad \qquad \qquad \qquad \qquad \ \text{with} \qquad \gf = \mathfrak{sl}_N, \mathfrak{so}_N, \mathfrak{sp}_{2N}, \mathfrak{g}_2, \mathfrak{f}_4, \mathfrak{e}_6, \mathfrak{e}_7, \mathfrak{e}_8 ~, \\ V_{k}(\sp_{2N}) \oplus L_{k}(\sp_{2N};\varpi_1) \qquad \text{where} \qquad k = -(N+1) + \frac{2N+1}{2u} ~,
    \end{cases}
\end{equation}
where $L_{k}(\sp_{2N};\varpi_1)$ denotes a module whose top space is in the fundamental representation of $\sp_{2N}$ with conformal weight $\frac{u}{2}$. All Lie algebras $\gf$ appearing above are simple except $\mathfrak{so}_4\cong \mathfrak{sl_2}\oplus\mathfrak{sl}_2$.

Thus, the full VOAs associated with $D_u(\gf)$ are conjectured to be boundary admissible affine Kac--Moody algebras, while those associated with $D_u(\mathfrak{sp}_{2N}^{\rm anom})$ are conjectured to be finite extensions of coprincipal admissible (or principal admissible when $N = 1$) affine Kac--Moody algebras whose levels are not boundary admissible. When $u = 1$, $k_{\gf} = 0$ and $k = -\frac{1}{2}$. Accordingly, the theories $D_1(\gf)$ and $D_1(\sp_{2N}^{\rm anom})$ correspond to the trivial theory and $N$ free hypermultiplets, respectively. In the remainder of the paper, we focus on interacting theories with $u \in \mathbb{Z}_{\geqslant 2}$.
\section{Schur indices as $\eta$-quotients}
\label{sec:Schureta}

In this section, we discuss the Schur indices of isolated class I $D_u(\gf)$ and $D_u(\sp_{2N}^{\rm anom})$ Argyres--Douglas theories. We show that, in both cases, the Schur index simplifies to an $\eta$-quotient and identify congruence subgroups under which it is invariant up to a phase.

\subsection{The $D_u(\gf)$ Argyres--Douglas SCFTs}

The vertex operator algebras associated with isolated class I $D_u(\gf)$ theories are given by boundary admissible affine Kac-Moody algebras $V_k(\gf)$. The vacuum character of $V_k(\gf)$, which coincides with the Schur index of the 4d theory, admits a simple expression in terms of finite-dimensional Lie algebra data \cite{kac2016remark} 
\begin{equation} \label{flavorvacchar}
    \chi_V(q,z) = \left( \frac{\eta(u \tau)}{\eta(\tau)} \right)^{\frac{(3 l - \text{dim} \gf)}{2}} \prod_{\alpha \in \Delta_+} \frac{\vartheta_{11}(u \tau, \alpha(z))}{\vartheta_{11}(\tau, \alpha(z))} ~,
\end{equation}
where $q = e^{2\pi i \tau}$, $l$ is the rank of the Lie algebra $\gf$, $\Delta_+$ is the set of positive roots of $\gf$, and $z$ belongs to a Cartan subalgebra $\mathfrak{h} \subset \mathfrak{g}$. The product representations for the Dedekind $\eta$ function and the Jacobi $\vartheta_{11}$ functions are given in Eqs.\ (\ref{eq:DEta}) and (\ref{prodrepstheta}).\footnote{The simplicity of \eqref{flavorvacchar} can also be understood from the proposed $\cN=1$ flow to free adjoint chirals \cite{Xie:2021omd,Maruyoshi:2023mnv}. Indeed, the corresponding $\cN=1$ indices specialise to the Schur indices of these isolated theories at $p=q^u$. This perspective will be explored more generally in \cite{Singh:2027xxx}.} 

This product expression makes the modular properties of the character explicit. Before studying the unflavoured limit, we first show that the flavoured vacuum character transforms as a Jacobi form of weight zero and index $k/2$, up to a phase, under $\Gamma_0(u)\subset\Gamma\coloneq{\rm SL}(2,\mathbb Z)$. We start by considering a general modular transformation
\begin{equation} \label{modtauzt}
    (\tau, z) \xrightarrow{\gamma \in \Gamma} \left( \frac{a \tau + b}{c \tau + d}, \frac{z}{c \tau + d}\right)~.
\end{equation}
The Dedekind $\eta$ and Jacobi $\vartheta_{11}$ functions transform under $\gamma \in \Gamma$ as follows, 
\begin{equation}
\begin{split}
    \eta(\tau) &\longrightarrow \eta(\gamma \cdot \tau) = \epsilon_1(\gamma) (c\tau + d)^{1/2} \eta(\tau) ~, \\
    \vartheta_{11}(\tau, z) &\longrightarrow \epsilon_2(\gamma) (c\tau + d)^{1/2} e^{\frac{i \pi c |z|^2}{(c \tau + d)}} \vartheta_{11}(\tau, z) ~.
\end{split}    
\end{equation}
Here $\epsilon_1(\gamma)$ and $\epsilon_2(\gamma)$ are phases independent of $\tau$ and $z$. For $\gamma\in\Gamma_0(u)$, define $\sigma_u: \tau \to u \tau$. Then
\begin{equation} \label{modtrans}
     \eta(u\tau) \xrightarrow{\gamma \ \in \Gamma_0(u)} \eta(\sigma_u \cdot  \gamma \cdot \tau) = \eta(M \cdot u\tau), \; \text{ where } M =\sigma_u \cdot \gamma \cdot \sigma_u^{-1} = \begin{pmatrix}
        a & bu \\ c/u & d
    \end{pmatrix} ~.
\end{equation}
Since $u|c$, we have $M\in\Gamma$, and hence \eqref{modtrans} simplifies to  
\begin{equation} \label{eq:etautransf}
    \eta(u\tau) \xrightarrow{\gamma \ \in \Gamma_0(u)} \epsilon_1(M) \left(\frac{c}{u}\,u\tau + d\right)^{1/2} \eta(u\tau) ~. 
\end{equation}
where $\epsilon_1(M)$ is an overall phase. Consequently, under a $\Gamma_0(u)$ modular transformation, the $\eta$ quotient in \eqref{flavorvacchar} transforms only by an overall phase 
\begin{equation}
    \left( \frac{\eta(u \tau)}{\eta(\tau)} \right)^{\frac{(3 l - \text{dim} \gf)}{2}} \xrightarrow{\gamma \in \Gamma_0(u)} \epsilon_\eta \left( \frac{\eta(u \tau)}{\eta(\tau)} \right)^{\frac{(3 l - \text{dim} \gf)}{2}} ~,
\end{equation}
Similarly, under $\gamma\in\Gamma_0(u)$, the Jacobi theta function $\vartheta_{11}(u\tau,z)$ transforms as
\begin{equation} \label{eq:jacobiauxtransf}
    \vartheta_{11}(u \tau, z) \xrightarrow{\gamma \in \Gamma_0(u)} \epsilon_2(M) (c \tau+d)^{1/2} e^{\frac{i \pi c |z|^2}{u(c \tau +d)}} \vartheta_{11}(u \tau, z) ~,
\end{equation}
where $\epsilon_2(M)$ is an overall phase. Consequently, the product of Jacobi theta ratios in the flavoured character in \eqref{flavorvacchar} transforms as
\begin{equation}
    \prod_{\alpha \in \Delta_+} \frac{\vartheta_{11}(u \tau, \alpha(z))}{\vartheta_{11}(\tau, \alpha(z))} \xrightarrow{\gamma \in \Gamma_0(u)} \epsilon_\vartheta e^{\frac{i \pi c h^\vee |z|^2 (1-u)}{(c \tau + d) u}} \prod_{\alpha \in \Delta_+} \frac{\vartheta_{11}(u \tau, \alpha(z))}{\vartheta_{11}(\tau, \alpha(z))} ~,
\end{equation}
where we have used the identity $\sum_{\alpha \in \Delta_+} (\alpha(z))^2 = h^\vee |z|^2$. Thus, at the principal boundary admissible level $k=h^\vee \frac{(1-u)}{u}$, the flavoured vacuum character in \eqref{flavorvacchar} transforms as a Jacobi form of weight zero and index $k/2$ under $\Gamma_0(u)$ (up to an overall phase),
\begin{equation} \label{conginv}
    \chi_V(q,z) \xrightarrow{\gamma \in \Gamma_0(u)} \epsilon e^{\frac{i \pi c k |z|^2}{(c \tau + d)}} \chi_V(q,z) ~,
\end{equation}
where $\epsilon$ is a phase independent of $(\tau, z)$.

We henceforth restrict to the unflavoured limit $z\to0$. In this limit we have the following simplification of each Jacobi theta ratio,
\begin{equation}
    \lim_{w\to0} \frac{\vartheta_{11}(\tau,w)}{w} = -2\pi\eta(\tau)^3 \; \Longrightarrow \; \lim_{w\to0} \frac{\vartheta_{11}(u\tau,w)}{\vartheta_{11}(\tau,w)} = \left(\frac{\eta(u\tau)}{\eta(\tau)}\right)^3 ~.
\end{equation}
Since $2|\Delta_+|={\rm dim}\gf-l$, the unflavoured vacuum character therefore simplifies to,   
\begin{equation} \label{bdadmchar}
    \mathcal{I}_{D_u(\gf)}(q) = \chi_{V}(q) = \left( \frac{\eta(u \tau)}{\eta(\tau)} \right)^{\text{dim} \gf} ~.
\end{equation}
This unflavoured character inherits invariance up to a phase under $\Gamma_0(u)$.

Therefore, we see that the Schur indices of isolated class I $D_u(\gf)$ theories are given by $\eta$ quotients that are invariant under $\Gamma_0(u)$ up to an overall phase. It is important to note here that the corresponding Schur indices only depend on the parameter $u$ and ${\rm dim}\gf$. This in particular implies that the unflavoured Schur indices of isolated class I $D_u(\mathfrak{sp}_{2N})$ and $D_u(\mathfrak{so}_{2N+1})$ theories are identical
\begin{equation}
    \mathcal{I}_{D_u(\sp_{2N})}(q) = \mathcal{I}_{D_u(\mathfrak{so}_{2N+1})}(q) ~,
\end{equation}
whenever $u$ is admissible for both algebras. Their modular properties therefore coincide, as discussed further in Section \ref{sec:Moduntwisted}.

\subsection{The $D_u(\sp^{\rm anom}_{2N})$ Argyres--Douglas SCFTs}

We now consider the isolated class I theories $D_u(\mathfrak{sp}_{2N}^{\rm anom})$, whose associated VOAs are finite extensions of affine Kac--Moody algebras at non-boundary admissible levels. To compute their Schur indices, we use one of the proposed realisations of these theories as nilpotent Higgsings of $D_u(\mathfrak{sp}_{2N+u-1})$ \cite{Xie:2019yds, Beem:2026peg}. At the level of the VOA, this corresponds to quantum Drinfel'd--Sokolov reduction of the boundary admissible affine VOA $V_k(\mathfrak{sp}_{2N+u-1})$. The corresponding character can once again be expressed as finite products of ratios of Dedekind $\eta$ and Jacobi $\vartheta_{11}$ and $\vartheta_{01}$ functions \cite{kac2016remark}.

Consider a principal boundary admissible affine Kac-Moody algebra $V_k(\gf)$ with $k = -h^\vee_\gf + \frac{h^\vee_\gf}{u}$. Let $\Delta_+$ be the set of positive roots of $\gf$. By the Jacobson--Morozov theorem, the nilpotent element $f$ of the specific quantum Drinfel'd--Sokolov reduction can be extended to an $\mathfrak{sl}_2$ triple $\{e,f,x\}$ with $x$ being the semisimple element of the $\mathfrak{sl}_2$ triple. The semisimple element $x$ provides a grading on the Lie algebra, 
\begin{equation}
    \gf = \bigoplus_{j} \gf_j \qquad \qquad \gf_j = \{v \in \gf: [x,v] = j v \} ~.
\end{equation}
Let $\Delta_j$ denote the roots of grade $j$\footnote{We use $(\alpha|x)$ and $\alpha(x)$ interchangeably in this paper.}, 
\begin{equation}
    \Delta_j = \{\alpha \in \Delta: (\alpha|x) = j\} ~.
\end{equation}
The unflavoured vacuum character of the reduced VOA is then given by\footnote{We have normalised the vacuum character so that the coefficient of the leading term in the $q$-series expansion is one. This differs from the normalisation in \cite{kac2016remark} by a factor of $(-i)^{|\Delta_+ \cap \Delta_0|}$.},
\begin{equation} \label{DSredchar}
\begin{split}
    \chi_{V}(q) &=  (-i)^{|\Delta_+\setminus\Delta_0|} q^{\frac{h^\vee}{2 u}|x|^2} \left( \frac{\eta(u\tau)}{\eta(\tau)} \right)^{\frac{3 \text{dim} \gf_0 - \text{dim} \gf}{2}} (\eta(\tau))^{\frac{\text{dim} \gf_0 + \text{dim} \gf_{1/2} - \text{dim} \gf}{2}} \\ &\qquad\quad \times \frac{\prod_{\alpha \in \Delta_+\setminus\Delta_0} \vartheta_{11}(u\tau, -\alpha(x) \tau)}{\left(\vartheta_{01} (\tau,0)\right)^{\frac{|\Delta_{1/2}|}{2}}} ~.
\end{split}
\end{equation}

Using the product representation in \eqref{prodrepstheta}, the theta functions in \eqref{DSredchar} become
\begin{equation}
    \begin{split}
        \vartheta_{11}(u \tau, -\alpha(x)\tau) &= iq^{\frac{u}{12}-\frac{\alpha(x)}{2}} \eta(u\tau) \prod_{n=1}^\infty (1 - q^{un - \alpha(x)}) (1 - q^{u(n-1) + \alpha(x)}) ~, \\
        \vartheta_{01}(\tau,0) &= q^{-1/24} \eta(\tau) \prod_{n=1}^\infty (1-q^{n-1/2})^2 ~.
    \end{split}
\end{equation}
Substituting these expressions into the reduced character in \eqref{DSredchar} gives
\begin{equation} \label{DSvaccharsimp1}
    \chi_V(q) = q^\beta \left( \frac{\eta(u\tau)}{\eta(\tau)} \right)^{\text{dim} \gf_0}\prod_{n=1}^\infty \frac{\prod_{\alpha \in \Delta_+\setminus\Delta_0}  (1 - q^{un - \alpha(x)}) (1 - q^{u(n-1) + \alpha(x)})}{(1-q^{n-1/2})^{\text{dim} \gf_{1/2}}} ~,
\end{equation}
where
\begin{equation}
    \beta = \frac{h^\vee |x|^2}{2u} + \frac{u}{24}(\text{dim} \gf - \text{dim} \gf_0) + \frac{1}{48} \text{dim} \gf_{1/2} - (\rho|x) ~,
\end{equation}
and $\rho$ is the Weyl vector of $\gf$. 

We now specialise to $\gf=\mathfrak{sp}_{2N+u-1}$ and the nilpotent orbit $\mathds O_{[u-1,1^{2N}]}$. The dual Coxeter number and dimension are $h^\vee = \frac{1}{2}(2N+u+1)$ and ${\rm dim}\gf = \frac{1}{2}(2N+u-1)(2N+u)$. The grading element $x$ is given by
\begin{equation}
    x = \text{diag}\left( \frac{u-2}{2}, \frac{u-4}{2}, \ldots, -\frac{(u-4)}{2}, -\frac{(u-2)}{2}, \underbrace{0, 0, \ldots, 0}_{2N} \right) ~.
\end{equation}
Its squared norm is $|x|^2 = \frac{u(u-1)(u-2)}{12}$. To evaluate the product over roots in \eqref{DSvaccharsimp1}, we need the values of $\alpha(x)$ and their multiplicities. These can be computed using symplectic pyramids associated with the partition labelling the nilpotent orbit \cite{Arakawa:2021ogm}. For the partition $[u-1,1^{2N}]$, the positive grades have the following multiplicities,
\begin{equation} \label{alphamult}
\begin{split}
    &\text{mult} \left\{ \alpha \in \Delta_+ : (x|\alpha) = \frac{2j-1}{2} \right\} = 2N, \qquad \qquad\ \ \ \textrm{when} \qquad 1\leqslant j \leqslant \frac{u-1}{2}~, \\
    &\text{mult} \left\{ \alpha \in \Delta_+ : (x|\alpha) = 2j-1\right\} = \frac{u+1-2j}{2}, \qquad \ \textrm{when} \qquad 1\leqslant j \leqslant \frac{u-1}{2}~, \\
    &\text{mult} \left\{ \alpha \in \Delta_+ : (x|\alpha) = 2j \right\} = \frac{u-1-2j}{2}, \qquad \qquad \textrm{when} \qquad 1\leqslant j \leqslant \frac{u-3}{2}~.
\end{split}
\end{equation}
In particular, ${\rm dim}\gf_{1/2}=2N$. Separating the half-integer and integer grades, we obtain 
\begin{equation}
\begin{split}
    \prod_{\substack{\alpha \in \Delta_+\setminus\Delta_0\\ \alpha(x) \in \mathbb{Z}_{\geqslant 0}+\frac{1}{2}}}  (1 - q^{un - \alpha(x)}) (1 - q^{u(n-1) + \alpha(x)}) &= \prod_{j=1}^{\frac{u-1}{2}}\left(\left(1-q^{un - \frac{2j-1}{2}}\right) \left(1-q^{un - u + \frac{2j-1}{2}}\right)\right)^{2N} ~, \\
    \prod_{\substack{\alpha \in \Delta_+\setminus\Delta_0\\ \alpha(x) \in \mathbb{Z}_{\geqslant 1}}}  (1 - q^{un - \alpha(x)}) (1 - q^{u(n-1) + \alpha(x)}) &= \prod_{j=1}^{u-1} \left(1 - q^{un-j} \right)^{\frac{u-1}{2}} ~.
\end{split}
\end{equation}
Taking products over $n$, we can express these factors in terms of Dedekind $\eta$ functions:
\begin{equation}
\begin{split}
    \prod_{n=1}^\infty \prod_{j=1}^{\frac{u-1}{2}}\left(\left(1-q^{un - \frac{2j-1}{2}}\right) \left(1-q^{un - u + \frac{2j-1}{2}}\right)\right)^{2N} &= q^{-\frac{uN}{24}} \left(\frac{\eta(u\tau)}{\eta(u\tau/2)}\right)^{2N} \prod_{n=1}^\infty (1-q^{n-\frac{1}{2}})^{2N} ~, \\
    \prod_{n=1}^\infty \prod_{j=1}^{u-1} \left(1 - q^{un-j} \right)^{\frac{u-1}{2}} &= q^{\frac{(u-1)^2}{48}} \left(\frac{\eta(u\tau)}{\eta(\tau)} \right)^{-\frac{(u-1)}{2}} ~.
\end{split}
\end{equation}
The vacuum character therefore becomes
\begin{equation}\label{eq:anomSchur_pre}
    \chi_V(q) = q^{\beta -\frac{uN}{24} + \frac{(u-1)^2}{48}} \left(\frac{\eta(u\tau)}{\eta(\tau)} \right)^{\text{dim} \gf_0 - \frac{(u-1)}{2}} \left(\frac{\eta(u\tau)}{\eta(u\tau/2)}\right)^{2N} ~.
\end{equation}
For the relevant Lie algebra and nilpotent orbit, the remaining quantities entering the leading exponent $\beta$ can be computed from,
\begin{equation}
\begin{split}
    \text{dim} \gf_0 &= N+\frac{(u-1)}{2} + 2N^2 \quad, \qquad \text{dim} \gf_{1/2} = 2N \\
    \sum_{\alpha \in \Delta_+} \alpha(x) &= \frac{(u-1)}{24}(6N(u-1) + (u+1)(2u-3))
\end{split}
\end{equation}
Consequently, it follows that the explicit power of $q$ is cancelled, and the Schur index of $D_u(\mathfrak{sp}_{2N}^{\rm anom})$ simplifies to the following $\eta$ quotient,
\begin{equation} \label{twistA2N}
    \mathcal{I}_{D_u(\mathfrak{sp}_{2N}^{\rm anom})}(q) =  \chi_V(q) = \left(\frac{\eta(u\tau)}{\eta(\tau)} \right)^{N(2N+1)} \left(\frac{\eta(u\tau)}{\eta(u\tau/2)}\right)^{2N}.
\end{equation}

This simplification is special to the extension and reduction considered here. Vacuum characters of coprincipal admissible affine Kac--Moody algebras at non-boundary levels are not generally $\eta$ quotients. For $D_u(\mathfrak{sp}_{2N}^{\rm anom})$, however, the character of the full extended VOA admits an $\eta$ quotient expression. Likewise, a general Drinfel'd--Sokolov reduction of a boundary admissible affine VOA need not yield an $\eta$ quotient; the reduction of $V_k(\sp_{2N+u-1})$ along $\mathds O_{[u-1,1^{2N}]}$ does.

The Schur index of the anomalous family also has a congruence subgroup transformation property analogous to that established in the previous subsection. Applying the same argument to the $\eta$ quotient expression in \eqref{twistA2N}, we find that it is invariant up to a phase under
\begin{equation}
    \Gamma_0(u) \cap \Gamma^0(2) ~. \nn
\end{equation}
Indeed, for $\gamma=\begin{pmatrix}a&b\\c&d\end{pmatrix}\in\Gamma_0(u) \cap \Gamma^0(2)$, the conditions $u\mid c$ and $2\mid b$ ensure that the rescaled transformations acting on $u\tau$ and $u\tau/2$ are represented by integer matrices of determinant one. Consequently, each of $\eta(\tau)$, $\eta(u\tau)$, and $\eta(u\tau/2)$ acquires the same weight factor $(c\tau+d)^{1/2}$, together with its respective phase. The weight factors cancel in both ratios in \eqref{twistA2N} leaving the expression invariant up to a phase.
\section{Modular orbits of Argyres--Douglas Schur indices}
\label{sec:Moduntwisted}

In this section, we use the $\eta$ quotient expressions derived in the previous section to study the modular orbits of the Schur indices of isolated class I Argyres--Douglas theories of interest. Their congruence subgroup transformation properties give upper bounds on the orders of the minimal MLDEs. Based on extensive numerical evidence, we also conjecture precise formulae for these orders. In several examples, we explicitly construct the cyclic modular representations and the corresponding minimal MLDEs.  

\subsection{Modular orbits and modular differential equations}
\label{subsec:prelim}

Admissible level affine Kac--Moody algebras are quasi-lisse: their associated varieties have finitely many symplectic leaves \cite{Arakawa:2010ni}. Consequently, the unflavoured characters of their simple ordinary modules satisfy finite-order monic modular linear differential equations (MLDE) \cite{Arakawa:2016hkg}. The solution space of such an equation carries a finite-dimensional representation of the modular group, with the vacuum character appearing as a component of a vector-valued modular form (VVMF).\footnote{We use the acronym VVMF for both vector-valued modular forms and vector-valued modular \emph{functions}, the latter corresponding to the case of weight-zero encountered in all our examples.} Among the MLDEs satisfied by the vacuum character, we refer to an equation of lowest order as a {\it minimal} MLDE; this equation need not be monic \cite{Beem:2021zvt}. We refer the reader to Appendix \ref{app_A:modfns} for a review of modular forms and modular differential operators.

In general, modular images of quasi-lisse characters may contain powers of $\log q$, or equivalently, polynomial dependence on $\tau$. For instance, such terms can arise from the vacuum character being a quasimodular form (see, {\it e.g.}, \cite{Beem:2021zvt,Pan:2021mrw,Pan:2025vyu}). However, in the case of admissible level affine Kac--Moody algebras and their Drinfel'd--Sokolov reductions considered here, the modular orbits of the corresponding vacuum characters have been shown to contain no logarithms \cite{Kac:1988qc,Arakawa:2021ogm,kac2025modular}.

Our object of interest is the cyclic modular representation spanned by the modular images of the vacuum character. In this subsection, we explain why its dimension coincides with the order of a minimal MLDE satisfied by the vacuum character. To this end, we first recall the standard Wronskian construction of an MLDE from a VVMF, familiar from the study of characters in rational CFTs \cite{Mathur:1988na} (see also \cite{franc2016hypergeometric}). The result we discuss below was established for holomorphic VVMFs of the full modular group in \cite{knopp2009logarithmic}.

Let $F=(f_1,f_2,\dots,f_n)^t$ be a weight-$k$ weakly holomorphic vector-valued modular form associated to a representation $\rho$ of $\Gamma'\subset\Gamma$, so that\footnote{As with Appendix \ref{app_A:modfns}, for our purposes, it is sufficient to restrict the discussion to $\Gamma' = \Gamma$ or $\Gamma' = \Gamma^0(2)$.}
\begin{equation}
    F\vert_k\gamma = \rho(\gamma) F \;,\quad \gamma\in\Gamma' ~.
\end{equation}
Let the span of its components be denoted by
\begin{equation}
    V_F = {\rm Span}_{\mathbb C} \{f_1,\dots,f_n\} \;,\quad r={\rm dim}_{\mathbb C} V_F ~.
\end{equation}
The transformation law implies that $V_F$ is invariant under $\Gamma'$. It follows that all components of $F$ satisfy a common order-$r$  modular linear differential equation,
\begin{equation}\label{eq:common_MLDE}
    \sum_{j=0}^r \left( \phi_{2(s+r-j)} \mathcal D_{(k)}^j \right) f_i(q) = 0 ~,
\end{equation}
where $\phi_{2d}$ are modular forms for $\Gamma'$ of weight $2d$ with a common multiplier, and $\phi_{2s}\not\equiv0$.

Such an MLDE can be constructed using the modular Wronskian. To this end, choose a basis $G\coloneq(g_1,g_2,\dots,g_r)^t$ of the space $V_F$. Since $V_F$ is closed under the action of $\Gamma'$, we have that
\begin{equation}
    G\vert_k\gamma = R(\gamma)G ~,
\end{equation}
which implies that $G$ itself is a weight-$k$ vector-valued modular form associated to the representation $R$ of $\Gamma'\subset\Gamma$.

Now define the Wronskian determinant operator
\begin{equation}
    \mathcal L[u] \coloneq {\rm det}
    \begin{pmatrix}
        u & \mathcal D_{(k)} u & \mathcal D_{(k)}^2 u & \cdots & \mathcal D_{(k)}^r u \\
        g_1 & \mathcal D_{(k)} g_1 & \mathcal D_{(k)}^2 g_1 & \cdots & \mathcal D_{(k)}^r g_1 \\
        \vdots & \vdots & \vdots & \ddots & \vdots \\
        g_r & \mathcal D_{(k)} g_r & \mathcal D_{(k)}^2 g_r & \cdots & \mathcal D_{(k)}^r g_r \\
    \end{pmatrix} ~,
\end{equation}
where $u$ is an arbitrary holomorphic function on the upper half plane. Upon substituting $u=g_a$ for any $a\in\{1,2,\dots,r\}$, the first row becomes identical to the $(a+1)$-st row implying that
\begin{equation}\label{eq:MLDE_ga}
    \mathcal L[g_a] = 0 \;,\quad a=1,2,\dots,r ~.
\end{equation}
By linearity, $\mathcal L$ therefore annihilates every element of $V_F$. Expanding along the first row gives
\begin{equation}
    \mathcal L[u] = \sum_{j=0}^r A_j\, \mathcal D_{(k)}^ju ~.
\end{equation}
Here, $A_j$ is the cofactor obtained by deleting the first row and the $(j+1)$-st column:
\begin{equation}
    A_j = (-1)^j {\rm det} \left( G, \mathcal D_{(k)}G, \dots, \mathcal D_{(k)}^{j-1}G, \mathcal D_{(k)}^{j+1}G, \dots, \mathcal D_{(k)}^rG \right) ~,
\end{equation}
where the retained columns are ordered by increasing derivative order $m$.

Note that the action of the Ramanujan--Serre derivative on a modular form extends to the components of a VVMF and hence furnishes a higher-weight VVMF, {\it i.e.},
\begin{equation}
    \left( \mathcal D_{(k)}^jG \right) \Big\vert_{k+2j}\gamma = R(\gamma) \mathcal D_{(k)}^jG \;,\quad \gamma\in\Gamma' ~.
\end{equation}
Each retained column $\mathcal D^m_{(k)} G$ transforms as a weight $(k+2m)$ VVMF associated to $R$. Taking the determinant therefore shows that $A_j$ has weight
\begin{equation}
    {\rm wt}(A_j) = \sum_{m=0, \ m\neq j}^r (k+2m) = rk+r(r+1)-2j ~,
\end{equation}
and multiplier ${\rm det}\,R$. In particular, the leading coefficient $A_r$ has modular weight
\begin{equation}
    {\rm wt}(A_r) = rk+r(r-1) \eqcolon 2s ~,
\end{equation}
and equals the modular weight of the Wronskian. Note that $s$ is not necessarily equal to the Wronskian index, denoted by $\ell$ in this paper. While the modular weight of the leading coefficient can be reduced by cancelling common modular factors among the coefficients $A_j$, provided no poles are introduced, the Wronskian index remains unchanged. Since the components of $G$ are linearly independent, $A_r\not\equiv0$, so $\mathcal L$ has order $r$ \cite{franc2016hypergeometric}. Setting $\phi_{2(s+r-j)}=A_j$ therefore gives the desired order $r$ MLDE for $\Gamma'$.\footnote{If any $A_j$ contains poles at the cusps, we can multiply the entire equation by a sufficiently large power $\Delta^M$ of the modular discriminant $\Delta=\eta^{24}$. This effectively shifts $s$ to $s+6M$ in \eqref{eq:common_MLDE}, leaving the order and solution space of the MLDE unchanged.} Finally, since every component $f_i$ is a linear combination of $g_a$, all components of $F$ satisfy this equation.

Conversely, if an MLDE of the form \eqref{eq:common_MLDE} admits $r$ linearly independent weakly holomorphic solutions, modular covariance implies that they transform as a weight-$k$ VVMF under $\Gamma'$. The coefficients obtained from the determinant construction may share a common modular factor. Cancelling such a factor leaves the order and solution space unchanged, but changes the overall weight of the coefficients. If the resulting leading coefficient is a non-zero constant, it can be normalised to one, giving a {\it monic} MLDE.

We now apply this construction to the vacuum character $\chi_0$, viewed as a component of a VVMF $\widehat\chi$. Its cyclic modular span is
\begin{equation}
    \mathcal A_{\chi_0} \coloneq {\rm Span}_{\mathbb C}\left( \chi_0\vert_k\gamma : \gamma\in\Gamma' \right) \subseteq V_{\widehat\chi} ~,
\end{equation}
where $V_{\widehat\chi}$ denotes the span of all components of $\widehat\chi$, and the inclusion may be proper. By construction, $\mathcal A_{\chi_0}$ is invariant under $\Gamma'$. Choosing a basis therefore gives a VVMF with $r_0={\rm dim}_{\mathbb C}\mathcal A_{\chi_0}$ linearly independent components. As established above, \eqref{eq:common_MLDE} then supplies an order $r_0$ MLDE satisfied by $\chi_0$. Conversely, any MLDE for $\Gamma'$ satisfied by $\chi_0$ also annihilates all its modular images, by modular covariance. Its solution space must therefore contain $\mathcal A_{\chi_0}$, so its order cannot be smaller than $r_0$. Thus, the minimal MLDE order is precisely ${\rm dim}_{\mathbb C}\mathcal A_{\chi_0}$.

This dimension need not equal the number of admissible modules. Not all admissible modules are ordinary, and the cyclic span generated by the vacuum character may be a proper subspace of the space spanned by the components of a larger VVMF.

\subsection{Orbit-Stabiliser and bounds on minimal MLDE order}

As discussed in Section \ref{sec:Schureta}, the Schur indices of the isolated class I $D_u(\gf)$ and $D_u(\mathfrak{sp}_{2N}^{\rm anom})$ theories are given by the $\eta$ quotients that are invariant up to a phase under the respective subgroup $H(u)\subset G$ defined in \eqref{eq:subgroups}. By the orbit-stabiliser theorem, the cardinality of the modular orbit, with images counted up to an overall phase, is bounded above by the subgroup index,
\begin{equation}
    D \coloneq [G:H(u)]
\end{equation}
The dimension of the cyclic modular representation $\mathcal A_{\chi_0}$ is consequently bounded above by $D$. There can be linear relations between the distinct modular images of the vacuum character, leading to a reduction in the dimension of the cyclic representation, or equivalently, the minimal MLDE order.

For the non-anomalous family $D_u(\gf)$, we have $G=\Gamma$ and $H(u)=\Gamma_0(u)$, which implies that
\begin{equation}
    D = [\Gamma:\Gamma_0(u)] = u\prod_{p\mid u}\left(1+\frac{1}{p}\right) ~,
\end{equation}
where the product runs over distinct prime divisors of $u$. Meanwhile, for the anomalous family $D_u(\mathfrak{sp}_{2N}^{\rm anom})$, we have $G=\Gamma^0(2)$ due to the Schur index being a series of half-integer powers of $q$, and $H(u)=\Gamma_0(u)\cap\Gamma^0(2)$. Since $u$ is odd, the index of this subgroup in the full modular group is
\begin{equation}
    [\Gamma:H(u)] = 3u\prod_{p\mid u}\left(1+\frac{1}{p}\right) ~,
\end{equation}
Using $[\Gamma:\Gamma^0(2)]=3$, we obtain
\begin{equation}
    D = [\Gamma^0(2):H(u)] = u\prod_{p\mid u}\left(1+\frac{1}{p}\right) ~,
\end{equation}
Thus both families obey the same upper bound
\begin{equation}\label{eq:modorbDug}
    {\rm Ord}(\mathcal D) \equiv {\rm dim}_{\mathbb C}\mathcal A_{\chi_0} \leqslant D = u\prod_{p\mid u}\left(1+\frac{1}{p}\right) ~,
\end{equation}
with the cyclic span taken under the corresponding group $G$. In particular, this bound depends only on $u$ and is independent of the flavour algebra $\gf$. It is saturated precisely when the modular images associated with the coset representatives are linearly independent \footnote{The orbit-stabiliser theorem can be used to derive similar bounds for the order of the minimal MLDE satisfied by the Schur indices of Argyres--Douglas SCFTs that are nilpotent Higgsings of the ones considered in this paper. However, for generic nilpotent Higgsings, the resulting bounds need not be sharp.}. In the following subsections, we present evidence that this bound is saturated for a large class of the isolated class I Argyres--Douglas theories of interest.
\subsection{The $D_u(\gf)$ Argyres--Douglas SCFTs}
We now study the cyclic modular representation generated by the Schur indices of the isolated class I $D_u(\gf)$ theories. Our main result, supported by extensive numerical evidence, is the following conjecture for the minimal MLDE order. \\

\begin{conj}[Non-anomalous family] \label{conj1}
    Let $\gf$ be simple and $u \in U_{D_u(\gf)}$, and denote by ${\rm Ord}\left(\mathcal{D}_{D_u(\gf)}\right)$ the dimension of the cyclic modular representation generated by its Schur index, or equivalently the minimal order of the associated MLDE. Then
    \begin{enumerate}
        \item For $ \gf = \mathfrak{sl}_{n\geqslant4}\;,\;\mathfrak{so}_{n\geqslant6}\;,\;\mathfrak{sp}_{2n\geqslant6}\;,\;\mathfrak f_4\;,\;\mathfrak e_{n=6,7,8} $, the modular-orbit bound is saturated
        \begin{equation}
            {\rm Ord}\left(\mathcal{D}_{D_u(\gf)}\right) = u\prod_{p|u}\left(1+\frac{1}{p}\right) ~.
        \end{equation}
        \item For $\gf = \mathfrak{sl}_3\;,\;\mathfrak{so}_5\simeq\mathfrak{sp}_4\;,\;\mathfrak g_2$, we have
        \begin{equation}
            {\rm Ord}\left(\mathcal{D}_{D_u(\gf)}\right) = u\prod_{\substack{p|u\\p\equiv1\mod h_{\gf}}}\left(1+\frac{1}{p}\right) ~,
        \end{equation}
        where $h_\gf$ is the Coxeter number of $\gf$.
        \item For $\gf=\mathfrak{sl}_2$, we have
        \begin{equation}
            {\rm Ord}\left(\mathcal{D}_{D_u(\mathfrak{sl}_2)}\right) = \prod_{p|u} \frac{p^{a_p}+1}{2} ~,
        \end{equation}
        where $u=\prod_{p|u}p^{a_p}$ is the prime factorisation of $u$.
    \end{enumerate}
\end{conj}
The first case comprises the flavour algebras of rank greater than two listed in \eqref{eq:ADtheories}, which feature a saturation of the upper bound imposed by the orbit-stabiliser argument. The remaining cases instead comprise simple flavour algebras of ranks one and two that may feature a failure to saturate the upper bound due to linear relations between the modular images. Equivalently, the above conjecture implies that the modular images associated with the corresponding coset representatives are always linearly independent for flavour algebras $\gf$ of rank greater than two, while at ranks one and two their linear independence is governed by the prime factorisation of $u$. We have checked the conjecture for all admissible $u<100$ and flavour algebras with ${\rm dim}\gf\leqslant3000$. The examples discussed below provide explicit evidence for $u=2,3,4,5$, and also include the semisimple case $\mathfrak{so}_4 \cong \mathfrak{sl}_2\oplus\mathfrak{sl}_2$. The Schur index of $D_u(\mathfrak{sl}_2)$ is known to satisfy an MLDE of order $(u+1)/2$ \cite{Beem:2017ooy}. Conjecture \ref{conj1} predicts that this order is minimal whenever $u$ is a prime power. When $u$ has at least two distinct prime divisors, the predicted minimal order is strictly smaller.

\subsubsection{The $D_3(\mathfrak{sl}_2)$ Argyres--Douglas theory}

As a point of reference, we begin with the $D_3(\mathfrak{sl}_2)$ (also known as the $(A_1,D_3)$) Argyres--Douglas theory. Its associated VOA is the principal boundary admissible affine vertex algebra $V_{-\frac43}(\mathfrak{sl}_2)$. The Schur index is given by the following $\eta$-quotient\footnote{Using combinatorial identities of the Rogers--Szeg\H{o} polynomials, it can be shown that the infrared formula for the Schur index obtained from the BPS quiver of this theory \cite{Cordova:2015nma} simplifies to the eta-quotient in \eqref{etaA1D3}.} 
\begin{equation} \label{etaA1D3}
    \mathcal{I}_{D_3(\mathfrak{sl}_2)}(q) = \left( \frac{\eta(3 \tau)}{\eta(\tau)} \right)^{3} ~.
\end{equation}
Following the discussion in the previous subsection, it should be clear that this Schur index is invariant up to a phase under the congruence subgroup $\Gamma_0(3)$. With the right slash action defined in Appendix \ref{app_A:modfns}, the representatives for the four right cosets in $\Gamma_0(3)\backslash \Gamma$ are,
\begin{equation}
    \{\textbf{1}, S, ST, ST^2 \} ~.
\end{equation}
After independently rescaling the modular images by non-zero constants (compensating for the $\tau$-independent phases), they form the components of a weight zero VVMF
\begin{equation} \label{VVMFD3sl2}
    \widehat\chi_{D_3(\sl_2)} = \left\{\left( \frac{\eta(3 \tau)}{\eta(\tau)} \right)^{3}, \left( \frac{\eta\left(\frac{\tau}{3}\right)}{\eta(\tau)} \right)^{3}, \left( \frac{\eta\left(\frac{\tau+1}{3}\right)}{\eta(\tau)} \right)^{3}, \left( \frac{\eta\left(\frac{\tau+2}{3}\right)}{\eta(\tau)} \right)^{3} \right\} ~.
\end{equation}
These four components are not linearly independent, as we will show below. Indeed, this is expected since it is already known that this Schur index satisfies the untwisted second-order MLDE with MLDO \cite{Beem:2017ooy}, 
\begin{equation} \label{D3sl2MLDE}
    \mathcal{D}_{D_3(\mathfrak{sl}_2)} =  \mathcal D^{2} - 15E_4(\tau)~.
\end{equation}
We now establish directly that this cyclic modular span has dimension two by determining all linear relations between the four components in \eqref{VVMFD3sl2}.

By evaluating the components at $3\tau$, clearing their common denominators, and absorbing constant phases into the coefficients, possible linear relations between the four VVMF components are equivalent to,
\begin{equation} \label{idNeq2}
   Q \coloneq a_0 q \left((q^9;q^9)_\infty\right)^3 + a_1 \left((q; q)_\infty \right)^3 + a_2 \left((\omega_3 q; \omega_3 q)_\infty \right)^3 + a_3 \left((\omega_3 ^2 q; \omega_3 ^2 q)_\infty \right)^3 \overset{!}{=} 0 ~,
\end{equation}
for some $a_0, a_1, a_2, a_3 \in \mathbb{C}$ (not all zero), and $\omega_3 = e^{2\pi i/3}$. We now show that the equation $Q = 0$ has a two-dimensional solution space in the parameters $\{a_0,a_1,a_2,a_3\}$.

Using the identity
\begin{equation}
    (q;q)_\infty^3 = \sum_{n\geqslant0} (-1)^n(2n+1) q^{\frac{n(n+1)}{2}} ~,
\end{equation}
the LHS of \eqref{idNeq2} can be simplified to the form 
\begin{equation}
    Q = \sum_{n \geqslant 0} (-1)^n (2n+1) \left(a_0 q^{\frac{9 n(n+1)}{2}+1} + (a_1 + a_2 \omega_3 ^{\frac{n(n+1)}{2}} + a_3 \omega_3 ^{n(n+1)} ) q^{\frac{n(n+1)}{2}} \right) ~.
\end{equation}
The coefficient of $q^{\frac{n(n+1)}{2}}$ in $Q$ can be computed to be,
\begin{equation}
    \left[q^{\frac{n(n+1)}{2}}\right]Q = 
\begin{cases}
    (-1)^n (2n+1)(a_1+a_2+a_3) &\textrm{when} \;\; \frac{n(n+1)}{2} \neq 1\mod9 ~, \\ 
    (-1)^{n+1}\frac{2n+1}{3}(a_0 - 3(a_1 + a_2 \omega_3 + a_3 \omega_3 ^2)) \quad &\textrm{when} \;\; \frac{n(n+1)}{2} = 1\mod9 ~.
\end{cases}
\end{equation}
Consequently, the LHS of \eqref{idNeq2} can be simplified to the following summation 
\begin{equation}
\begin{split}
    Q &= \sum_{\substack{n \geqslant0: \\  \frac{n(n+1)}{2} \neq 1~\text{mod}~9}} (-1)^n (2n+1)(a_1 + a_2 + a_3)q^{\frac{n(n+1)}{2}} \\ &+ \sum_{\substack{n \geqslant0: \\ \frac{n(n+1)}{2} = 1~\text{mod}~9}} (-1)^{n+1} \frac{2n+1}{3} (a_0 - 3(a_1 + a_2\omega_3 + a_3\omega_3^2)) q^{\frac{n(n+1)}{2}}~.
\end{split}
\end{equation}
The two series on the right have distinct supports and thus the solution space of $Q=0$ is given by
\begin{equation}
    a_1+a_2+a_3 = 0\;\;,\quad a_0=3\left(a_1+a_2\omega_3+a_3\omega_3^2\right) ~.
\end{equation}
This proves that there are indeed two relations between the four VVMF components in \eqref{VVMFD3sl2}. Equivalently, for arbitrary $a_1,a_2\in\mathbb C$, we have the identity  
\begin{equation} \label{relationueq3Neq2}
\begin{split}
    3(a_1(1-\omega_3 ^2) &+ a_2(\omega_3 - \omega_3 ^2)) q \left((q^9;q^9)_\infty\right)^3 \\ &+ a_1 \left((q; q)_\infty \right)^3 + a_2 \left((\omega_3 q; \omega_3  q)_\infty \right)^3 - (a_1 + a_2) \left((\omega_3 ^2 q; \omega_3 ^2 q)_\infty \right)^3 = 0 ~.
\end{split}
\end{equation}
Therefore, the unflavoured Schur index of $D_3(\mathfrak{sl}_2)$ has cyclic modular span of dimension two, establishing that the MLDE in \eqref{D3sl2MLDE} is minimal.

\subsubsection{Prime $u$}

We now proceed to generalise the discussion of the VVMF and modular properties of $D_3(\mathfrak{sl}_2)$ to the full $D_u(\mathfrak{g})$ family. The unflavoured Schur indices of these theories are given by the $\eta$ quotient in \eqref{bdadmchar}, 
\begin{equation}
    \mathcal{I}_{D_u(\mathfrak{g})}(q) = \left( \frac{\eta(u \tau)}{\eta(\tau)} \right)^{\text{dim} \gf} ~,
\end{equation}
and are invariant under the $\Gamma_0(u)$ congruence subgroup (up to an overall phase). When $u$ is prime, there are $u+1$ right (or left) cosets of $\Gamma_0(u)$ in the full modular group SL$(2,\mathbb{Z})$, and the representatives for $\Gamma_0(u)\backslash\Gamma$ are given by, 
\begin{equation} \label{uprimecosetreps}
    \{\mathbf{1}, S, ST, \ldots, ST^{u-1}\}
\end{equation}
After rescaling the individual components by non-zero constants, the VVMF associated to this Schur index can be expressed as 
\begin{equation} \label{vvmf}
    \widehat\chi_{D_u(\gf)} = \left\{\left( \frac{\eta(u \tau)}{\eta(\tau)} \right)^{\text{dim}\gf}, \left( \frac{\eta\left(\frac{\tau}{u}\right)}{\eta(\tau)} \right)^{\text{dim}\gf}, \left( \frac{\eta\left(\frac{\tau+1}{u}\right)}{\eta(\tau)} \right)^{\text{dim}\gf}, \ldots, \left( \frac{\eta\left(\frac{\tau+u-1}{u}\right)}{\eta(\tau)} \right)^{\text{dim}\gf} \right\}
\end{equation}
The minimal MLDE order equals the dimension of the span of these $u+1$ components. As the preceding example illustrates, linear relations can reduce this dimension below the subgroup-index bound in \eqref{eq:modorbDug}. Following the discussion for $D_3(\mathfrak{sl}_2)$, such a reduction occurs precisely when there exist complex coefficients $a_0,a_1,\dots,a_u$, not all zero, such that
\begin{equation} \label{Pochhidentity}
    a_0 q^{\frac{(u^2-1)}{24} \text{dim}\gf} \left((q^{u^2}; q^{u^2})_\infty\right)^{\text{dim}\gf} + \sum_{i = 1}^u a_i \left((\omega_u^{i-1} q; \omega_u^{i-1} q)_\infty\right)^{\text{dim}\gf} = 0
\end{equation}
where $\omega_u = e^{2\pi i/u}$.

Determining these relations is computationally more efficient than constructing the MLDE directly. As elucidated in Section \ref{subsec:prelim}, the modular images span the full solution space of the minimal MLDE and any linearly independent subset spanning the same space supplies a basis. We illustrate this procedure for $u=2,3,5$, for which the subgroup-index bounds are three, four, and six, respectively. 

\subsubsection*{Example 1: $D_2(\gf)$ theories}

For $u=2$, the VVMF in \eqref{vvmf} has three components. For admissible theories with ${\rm dim}\gf\neq8$, we find that all three components are linearly independent, giving minimal MLDE order three. We have checked this for ${\rm dim\gf\leqslant3000}$, where the associated minimal modular linear differential operator (MLDO) takes the form\footnote{For $\gf = \mathfrak{sl}_N$, this reproduces the general form of the MLDE for the isolated class I $D_2(\mathfrak{sl}_N)$ Argyres--Douglas theories, found in \cite{Jiang:2024baj}. }
\begin{equation} \label{D2gNMLDE}
    \mathcal{D}_{D_2(\gf)} =  
\mathcal D^{3}
-\frac{5}{16}\Bigl(3(\dim\gf)^2-24\,\dim\gf+128\Bigr)\,E_4(\tau)\,\mathcal D^{1}
+\frac{35}{64}\,(\dim\gf)^2\bigl(\dim\gf-24\bigr)\,E_6(\tau)~.
\end{equation}
For the subfamily $D_2(\mathfrak{sl}_N)$, we also compute the nilpotency index in Appendix \ref{app:nilpotency}, and find that the conjectured inequality between the nilpotency index and the Coulomb branch rank in \cite{Deb:2025cqr} is saturated, \emph{i.e.}, $\mathfrak{n} = 1 + \mathfrak{r}$, furnishing an interesting family of examples where the order of the minimal MLDE is smaller than the nilpotency index, \textit{i.e.}, $\mathrm{Ord}(\mathcal{D}_{D_2(\mathfrak{sl}_N)}) < \mathfrak{n}$ for $N \geqslant 7$.

The exceptional case ${\rm dim}\gf=8$ corresponds to $\gf=\mathfrak{sl}_3$. Here the relation,
\begin{equation}
    16 q \left((q^4;q^4)_\infty\right)^8 + \left((q; q)_\infty \right)^8 - \left((-q; -q)_\infty \right)^8 = 0 ~,
\end{equation}
reduces the cyclic span to dimension two. This relation follows from the Jacobi identity in \eqref{identities} after evaluating it at $2\tau$, using the product representations, and clearing common factors. Therefore, in this case only two out of the three modular images are linearly independent and the minimal MLDE order is consequently two. The corresponding MLDO is simply given by \cite{Beem:2017ooy}, 
\begin{equation} \label{D2sl3MLDE}
    \mathcal{D}_{D_2(\mathfrak{sl}_3)} =  \mathcal D^{2} - 40E_4(\tau) ~.
\end{equation}

\subsubsection*{Example 2: $D_3(\gf)$ theories}

For $u=3$, the VVMF in \eqref{vvmf} has four components. For admissible theories with ${\rm dim}\gf\notin\{3,6\}$, we find no linear relations among them, giving the minimal MLDE order four. The corresponding MLDO can be expressed as
\begin{equation}\label{D3gMLDE}
\begin{split}
\mathcal{D}_{D_3(\gf)} &=
\mathcal D^{4}
- \frac{10}{3}\Bigl((\dim\gf)^2 - 6\,\dim\gf + 18\Bigr) E_4(\tau)\,\mathcal D^{2} \\
&\quad + \frac{140}{27}\Bigl((\dim\gf)^3 - 18(\dim\gf)^2 + 45\,\dim\gf - 81\Bigr) E_6(\tau)\,\mathcal D^{1} \\
&\quad - \frac{25}{27}(\dim\gf)^2\bigl(\dim\gf - 12\bigr)\bigl(\dim\gf - 24\bigr)\,E_4^2(\tau) ~.
\end{split}
\end{equation}

For ${\rm dim}\gf=3$, this is simply the $D_3(\mathfrak{sl}_2)$ case already discussed, which has minimal MLDE order two. For ${\rm dim}\gf=6$, corresponding to $\mathfrak{so}_4\cong\mathfrak{sl_2}\oplus\mathfrak{sl_2}$, the relation
\begin{equation}
    -27 q^2((q^9;q^9)_\infty)^6 + ((q;q)_\infty)^6 + \omega_3  ((\omega_3  q;\omega_3  q)_\infty)^6 + \omega_3 ^2 ((\omega_3 ^2 q;\omega_3 ^2 q)_\infty)^6 = 0
\end{equation}
reduces the cyclic modular span to dimension three. The corresponding minimal MLDO is 
\begin{equation}
    \mathcal{D}_{D_3(\mathfrak{so}_4)} = \mathcal{D}^{3} - 60 E_4(\tau) \mathcal{D}^{1} - 420 E_6(\tau) ~.
\end{equation}

\subsubsection*{Example 3: $D_5(\gf)$ theories}

For $u=5$, the VVMF has six components. For admissible theories with ${\rm dim}\gf\notin\{3,8,14\}$, we find these components to be linearly independent, giving minimal MLDE order six. The corresponding MLDO can be expressed as 
\begin{equation}\label{D5g}
\begin{split}
    \mathcal{D}_{D_5(\gf)} &= E_6(\tau)\mathcal{D}^{6}
    - \frac{60}{7}E_4(\tau)^2\,\mathcal{D}^{5}
    -4\bigl(3\alpha^2 - 12\alpha + 23\bigr)E_4(\tau)E_6(\tau)\,\mathcal{D}^{4} \\
    &\quad + \left(
    \frac{240}{7}\bigl(3\alpha^2 - 12\alpha + 23\bigr)E_4(\tau)^3
    + \frac{28}{5}\bigl(8\alpha^3 - 123\alpha^2 + 324\alpha - 495\bigr)E_6(\tau)^2
    \right)\mathcal{D}^{3} \\
    &\quad - \frac{16}{25}\bigl(45\alpha^4 - 960\alpha^3 + 5145\alpha^2 - 5100\alpha + 3521\bigr)E_4(\tau)^2E_6(\tau)\,\mathcal{D}^{2} \\
    &\quad + \frac{32}{875}\Bigl(
    150\bigl(45\alpha^4 - 960\alpha^3 + 5145\alpha^2 - 5100\alpha + 3521\bigr)E_4(\tau)^4 \\
    &\qquad\qquad\quad + 49\bigl(12\alpha^5 - 795\alpha^4 + 12620\alpha^3 - 58950\alpha^2 + 47208\alpha - 30730\bigr)
    E_4(\tau)E_6(\tau)^2
    \Bigr)\mathcal{D}^{1} \\
    &\quad - \frac{784}{125}\alpha^2(\alpha-6)(\alpha-12)(\alpha-18)(\alpha-24)
    E_6(\tau)^3 \, ,
\end{split}
\end{equation}
where $\alpha = \text{dim}\gf$. Note that as opposed to the MLDOs presented so far, this is a non-monic MLDO with Wronskian index $\ell = 3$.

For ${\rm dim}\gf=3$, corresponding to $\gf=\mathfrak{sl}_2$, there are three independent relations among the six modular images. The minimal MLDE therefore has order three and agrees with the known MLDO \cite{Beem:2017ooy}, 
\begin{equation} \label{D5sl2MLDE}
    \mathcal{D}_{D_5(\mathfrak{sl}_2)} =  \mathcal D^{3} - \frac{236}{5}E_4(\tau) \mathcal{D}^{1} - \frac{756}{5} E_6(\tau)~.
\end{equation}
For ${\rm dim}\gf=8$ and ${\rm dim}\gf=14$, corresponding to $\mathfrak{sl}_3$ and $\mathfrak g_2$, respectively, there is one independent relation, giving minimal order five. The corresponding MLDOs are given by
\begin{equation} \label{D5sl3andg2MLDE}
\begin{split}
    &\mathcal{D}_{D_5(\mathfrak{sl}_3)} =  \mathcal D^{5} - 476E_4(\tau) \mathcal{D}^{3} - \frac{13692}{5} E_6(\tau) \mathcal{D}^{2} + \frac{243184}{25} E_4(\tau)^2 \mathcal{D}^{1} + \frac{917504}{25} E_4(\tau) E_6(\tau)~, \\
    &\mathcal{D}_{D_5(\mathfrak{g}_2)} =  \mathcal D^{5} - 1772E_4(\tau) \mathcal{D}^{3} + 35364 E_6(\tau) \mathcal{D}^{2} - \frac{560336}{25} E_4(\tau)^2 \mathcal{D}^{1} - \frac{1404928}{25} E_4(\tau) E_6(\tau)~.
\end{split}
\end{equation}

\subsubsection{Composite $u$}

So far, we have focused on $u$ prime using closed-form expressions for the modular images in \eqref{vvmf}. For composite $u$, additional coset representatives appear which make a completely general treatment technically challenging. Nevertheless, a convenient choice of right coset representatives is given by \cite{nie2024connected},
\begin{equation} \label{cosetrepsgen}
    \begin{split}
        &ST^i \qquad, \qquad \qquad \ \ \ -\left \lfloor \frac{(u-1)}{2} \right \rfloor \leqslant i \leq \left \lfloor \frac{u}{2} \right \rfloor, \\
        &S T^{j} ST^m \qquad, \qquad -\left \lfloor \frac{(u-1)}{2} \right \rfloor \leqslant j \leqslant \left \lfloor \frac{u}{2} \right \rfloor, \ \ \text{gcd}(j,u) > 1, \ \ 0 \leqslant m \leqslant M_j ~,
    \end{split}
\end{equation}
where $M_j = \text{min} \{ m \in \mathbb{N}:  \text{gcd}(mj-1, u) = 1  \} - 1$. When $u$ is prime, only $j=0$ contributes to the second line, recovering the representatives in \eqref{uprimecosetreps}.

Although Conjecture \ref{conj1} has been checked for all relevant $u<100$ as dictated by \eqref{eq:urange1}, we only consider two families of composite $u$ for illustration: prime powers $u=p^n$ and products $u = pq$ of two primes. The former generalises the preceding discussion which concerns $n=1$. The right coset representatives in this case follow directly from \eqref{cosetrepsgen}:\footnote{For $u=p^n$, the condition $\gcd(j,p^n)>1$ is equivalent to $p|j$. Consequently, $\gcd(j-1,p^n)=1$, so $M_j=0$. Since $ST^{j+p^n}S$ and $ST^jS$ represent the same right coset, we may take $j=0,p,\dots,p(p^{n-1}-1)$. The value $j=0$ gives the identity coset.}
\begin{equation} \label{cosetrepscomposite}
\begin{split}
    \{&\textbf{1}, S, ST, \ldots, ST^{p^n-1}, \\ & ST^p S, ST^{2p}S, \ldots, ST^{p(p^{n-1}-1)}S \}
    \end{split}
\end{equation}
As a consistency check, we note that there are $p^{n-1}(p+1)$ representatives in \eqref{cosetrepscomposite}, equalling the index $[\Gamma:\Gamma_0(p^n)]$. To find the full VVMF, we first make some general observations about Dedekind $\eta$-quotients. Up to an overall non-zero constant, the action of $ST^jS$, where $j$ is a multiple of $p$, parameterising the additional representatives in \eqref{cosetrepscomposite}, is 
\begin{equation} \label{modtransfcomp}
    \left(\frac{\eta(p^n \tau)}{\eta(\tau)} \right)^{\text{dim} \mathfrak{g}} \xrightarrow{ST^jS} \left(\frac{\eta\left( \frac{-1+j \tau}{p^n \tau} \right)}{ \sqrt{\tau}\, \eta(\tau)} \right)^{\text{dim} \mathfrak{g}} ~.
\end{equation}
Define $i = j/p \in \{1,2,\ldots, p^{n-1}-1 \}$. We can write $i = p^s r$ where $0 \leqslant s \leqslant n-2$ and $(r,p) = 1$ where both $r$ and $s$ depend on $i$. 

The numerator on the RHS of \eqref{modtransfcomp} can be simplified using a modular transformation. Let $\tau'=(-1+j\tau)/p^n\tau$ and consider the modular transformation $\tau'\to \gamma \tau'$ with
\begin{equation}
    \gamma = \begin{pmatrix}
        a_{r,s} & b_{r,s} \\ p^{n-s-1} & -r 
    \end{pmatrix} ~.
\end{equation}
Since $\gcd(p^{n-s-1},r) = 1$, B\'ezout's lemma guarantees the existence of integers $a_{r,s},b_{r,s}$ such that $a_{r,s} r + b_{r,s} p^{n-s-1} = -1$. Thus ${\rm det}\gamma=1$ and $\gamma$ is an element of SL$(2,\mathbb Z)$. This transformation simplifies \eqref{modtransfcomp} up to an overall non-zero constant to 
\begin{equation} \label{eq:VVMFcompsimp}
    \left(\frac{\eta(p^n \tau)}{\eta(\tau)} \right)^{\text{dim} \mathfrak{g}} \xrightarrow{ST^jS} \left(\frac{\eta\left(p^{2 s+2-n} \tau + \frac{a_{r,s}}{p^{n-s-1}} \right)}{\eta(\tau)} \right)^{\text{dim} \mathfrak{g}} 
\end{equation}
where $a_{r,s} r = -1~\text{mod}~p^{n-s-1}$. Consequently, the full collection of VVMF components, up to constant normalisations, is 
\begin{equation}\label{vvmfcomposite}
    \begin{split}
        \widehat\chi_{D_{p^n}(\gf)} &= \left\{ \left( \frac{\eta(p^n\tau)}{\eta(\tau)} \right)^{\rm dim\;\gf} \right\} \cup \left\{ \left( \frac{\eta(\frac{\tau+a}{p^n})}{\eta(\tau)} \right)^{\rm dim\;\gf} \;:\; a \in \{0,1,\ldots,p^n-1\} \right\} \\
        &\qquad\quad \cup \left\{ \left(\frac{\eta\left(p^{2 s+2-n} \tau + \frac{a_{r,s}}{p^{n-s-1}} \right)}{\eta(\tau)} \right)^{\text{dim} \mathfrak{g}}  \;:\;
        \begin{gathered}
            0 \leqslant s \leqslant n-2 ~, \\
            1 \leqslant r < p^{n-s-1} ~, \\
            \gcd(r,p)=1
        \end{gathered} \right\} ~.
    \end{split}
\end{equation}
The final block includes all allowed values of $s$ and contains $p^{n-1}-1$ components. With the full VVMF at hand, one can determine the dimension of the span of its components by finding linear relations between them, as in the prime case.

Similarly, when $u = pq$, with $p$ and $q$ distinct primes, \eqref{cosetrepsgen} gives the right coset representatives
\begin{equation}
    \begin{split}
        \{{\bf 1}\} &\cup \{ ST^a \;:\; 0\leqslant a < pq \} \\
        &\cup \{ ST^{\alpha p}S \;:\; 1 \leqslant \alpha < q \} \cup \{ ST^{\beta q}S \;:\; 1 \leqslant \beta < p \} \\
        &\cup \{ ST^{j_1}ST \;:\; j_1\equiv0\;{\rm mod}\;p \;,\; j_1\equiv1\;{\rm mod}\;q \} \\
        &\cup \{ ST^{j_2}ST \;:\; j_2\equiv0\;{\rm mod}\;q \;,\; j_2\equiv1\;{\rm mod}\;p \} ~,
    \end{split}
\end{equation}
with $0 \leqslant j_1,j_2 < pq$. These are $(p+1)(q+1)$ representatives, in agreement with the congruence subgroup index $[\Gamma:\Gamma_0(pq)]$. As with the case of $u=p^n$, the modular transformation properties of Dedekind $\eta$-functions enable an exact determination of the full VVMF, whose components can then be systematically examined for linear relations.

\subsubsection*{Example 4: $D_4(\gf)$ theories}

To see how this works in practice, consider the simplest composite case $u=2^2=4$. The Schur index of $D_4(\gf)$ is invariant under $\Gamma_0(4)$, up to a possible phase. Specialising \eqref{cosetrepscomposite} to $p=n=2$ gives the representatives
\begin{equation}
    \{ {\bf 1}, S, ST, ST^2, ST^3, ST^2S \} ~.
\end{equation}
Consequently, the full VVMF in which the unflavoured Schur index transforms is
\begin{equation} \label{vvmfD4g}
\begin{split}
    &\widehat\chi_{D_4(\gf)} = \left\{\left( \frac{\eta(4 \tau)}{\eta(\tau)} \right)^{\text{dim}\gf}, \left( \frac{\eta\left(\frac{\tau}{4}\right)}{\eta(\tau)} \right)^{\text{dim}\gf}, \left( \frac{\eta\left(\frac{\tau+1}{4}\right)}{\eta(\tau)} \right)^{\text{dim}\gf}, 
    \right. \\ &\left. \qquad \qquad \left( \frac{\eta\left(\frac{\tau+2}{4}\right)}{\eta(\tau)} \right)^{\text{dim}\gf}, \left( \frac{\eta\left(\frac{\tau+3}{4}\right)}{\eta(\tau)} \right)^{\text{dim}\gf},  \left( \frac{\eta\left(2 \tau\right)^3}{\eta(4\tau) \eta(\tau)^2} \right)^{\text{dim}\gf}\right\} ~,
\end{split}
\end{equation}
where we have used the half-shift identity: $\eta\left(\tau + \frac{1}{2} \right) = e^{\frac{i\pi}{24}}\frac{\eta(2\tau)^3}{\eta(4 \tau) \eta(\tau)}$ to rewrite the last component of the VVMF, after absorbing the constant phase.

For admissible theories with ${\rm dim}\gf\neq8$, we have checked that up to ${\rm dim}\gf=3000$, there are no linear relations between the six components in \eqref{vvmfD4g}. In these cases, their span has dimension six, and the minimal MLDE satisfied by the Schur index has order six.

In the exceptional case ${\rm dim}\gf = 8$, corresponding to $\gf = \mathfrak{sl}_3$, there are two independent linear relations between the six components of the VVMF. These can be expressed as the two-parameter family
\begin{equation}
    a_0 \chi_0 + a_1 \chi_1 +\frac{e^{i\pi/3}}{256}(a_0 + 256 a_1) \chi_2 + e^{2\pi i/3} a_1 \chi_3  - \frac{1}{256}(a_0 + 256 a_1) \chi_4 - \frac{a_0}{16} \chi_5 = 0
\end{equation}
where $\chi_i: i = 0,1,\ldots, 5$ denote the different components of the VVMF, and $a_0,a_1\in\mathbb C$. These relations imply that the dimension of their span is four. Indeed, this is reflected in the fact that the minimal MLDE satisfied by this Schur index takes the form
\begin{equation}
   \mathcal{D}_{D_4(\mathfrak{sl}_3)} = \mathcal D^{4} - 265E_4(\tau)\,\mathcal D^{2} -875 E_6(\tau)\,\mathcal D^{1} ~.
\end{equation}

To summarise, these computations provide substantial evidence for Conjecture \ref{conj1}, with the reduction in the order of the minimal MLDE from the subgroup-index bound for $D_u(\gf)$ Argyres--Douglas SCFTs with rank$(\gf) \leqslant 2$ arising from certain combinatorial identities between $\eta$ quotients. 
\subsection{The $D_u(\sp^{\rm anom}_{2N})$ Argyres--Douglas SCFTs}

We now turn to the VVMFs and their dimensions for the isolated class I anomalous $D_u(\mathfrak{sp}_{2N}^{\rm anom})$ family. Our main result, again supported by substantial numerical evidence, is the analogue of Conjecture \ref{conj1} for this family. \\

\begin{conj}[Anomalous family] \label{conj2}
    Let $u \in U_{D_u(\mathfrak{sp}_{2N}^{\rm anom})}$, and denote by ${\rm Ord}\left(\mathcal{D}_{D_u(\mathfrak{sp}_{2N}^{\rm anom})}\right)$ the dimension of the cyclic modular representation generated by its Schur index, or equivalently the minimal order of the associated twisted MLDE. Then for $N>2$, the modular-orbit bound is saturated
    \begin{equation}
        {\rm Ord}\left(\mathcal{D}_{D_u(\mathfrak{sp}_{2N}^{\rm anom})}\right) = u\prod_{p|u}\left(1+\frac{1}{p}\right) ~,
    \end{equation}
    while for $N=2$ we have
    \begin{equation}
        {\rm Ord}\left(\mathcal{D}_{D_u(\mathfrak{sp}_{4}^{\rm anom})}\right) = u\prod_{\substack{p|u\\p\equiv1\;({\rm mod}\;4)}}\left(1+\frac{1}{p}\right) ~.
    \end{equation}
    Furthermore, for $N = 1$, we have
        \begin{equation}
            {\rm Ord}\left(\mathcal{D}_{D_u(\mathfrak{sp}_{2}^{\rm anom})}\right) = \prod_{p|u} \frac{p^{a_p}+1}{2} ~,
        \end{equation}
    where $u=\prod_{p|u}p^{a_p}$ is the prime decomposition of $u$.
\end{conj}
We have verified this conjecture for all admissible pairs $(N,u)$ with $N \leqslant 50$ and $u < 100$.

\subsubsection*{Improved upper bound on MLDE order for $D_u(\sp_{2N}^{\rm anom})$}

When $N = 1$, we have $\sp_2 \cong \mathfrak{sl}_2$. One can then analytically improve the upper bound on the minimal MLDE order from the subgroup-index bound in \eqref{eq:modorbDug}. In particular, we can construct $(u+1)/2$ combinations of admissible characters with well-defined unflavoured limits such that their span is closed under the action of the modular group $\Gamma^0(2)$. While numerical evidence suggests that the minimal MLDE order is given by Conjecture \ref{conj2}, it is satisfying that an analytical argument can already improve the subgroup-index bound. 

The counting follows a strategy similar to that used in \cite{Beem:2017ooy} for $D_u(\mathfrak{sl}_2) \cong (A_1,D_u)$ Argyres--Douglas theories. For odd $u$, their associated VOA is the boundary admissible affine vertex algebra $V_{-2+\frac{2}{u}}(\mathfrak{sl}_2)$. Its admissible characters yield $(u+1)/2$ independent regular combinations in the unflavoured limit, including the vacuum character as discussed in \cite{Kac:1988qc,Mukhi:1989bp}.

Consider the affine subalgebra $V_{-2+\frac{3}{2u}}(\mathfrak{sl}_2)$ of the VOA of the anomalous theory. Including the vacuum module, this algebra has $4u$ admissible highest-weight modules, labelled by $\mathfrak{sl}_2$ spin
\begin{equation} \label{eq:su2spin}
    j_{(n,m)} = \frac{2un-3m}{4u}, \qquad n = 0,1 \qquad \text{and} \qquad m = 0,1,\ldots, 2u-1 ~.
\end{equation}
The conformal dimensions of these modules are given by
\begin{equation}
    h_{(n,m)} = \frac{2u j_{(n,m)}(j_{(n,m)}+1)}{3} ~.
\end{equation}
We denote these modules and their conformal primaries by $M^{(u)}_{n,m}$ and $\phi_{(n,m)}^{(u)}$, respectively. The module $L_{-2+\frac{3}{2u}}(\mathfrak{sl}_2, \varpi_1)$ is generated by an operator in the fundamental representation of $\mathfrak{sl}_2$, with spin $1/2$. From \eqref{eq:su2spin}, it corresponds to $n=1,m=0$, and has the expected conformal dimension $h_{(1,0)} = \frac{u}{2}$. Hence, $\mathbb{V}[D_u(\sp_2^{\rm anom})] \cong M^{(u)}_{0,0} \oplus M^{(u)}_{1,0}$. 

Fusion with the simple module $M_{(1,0)}^{(u)}$ exchanges the two modules $M_{(0,m)}^{(u)}$ and $M_{(1,m)}^{(u)}$. In particular,
\begin{equation} \label{eq:su2rules}
    \phi^{(u)}_{(1,0)} \times \phi^{(u)}_{(n,m)} = \phi^{(u)}_{(1-n,m)} ~,
\end{equation}
where $n = 0,1$ and $m = 0,1,\dots,2u-1$. For the OPE of the corresponding operators (via the state/operator correspondence) to be well-defined, {\it i.e.} not have any branch cuts, we need
\begin{equation}
    h_{(1,0)} + h_{(n,m)} - h_{(1-n,m)} \in \mathbb{Z} ~.
\end{equation}
The LHS is $m/2$ for $n=0$ and $u-m/2$ for $n=1$, and thus requires $m$ to be even. Consequently, out of the $4u$ admissible modules of the affine Kac-Moody subalgebra $V_{-2+\frac{3}{2u}}(\mathfrak{sl}_2)$, exactly $2u$ of these are local with respect to the extension, and these are paired up into $u$ simple modules of the full VOA $\mathbb{V}[D_u(\sp_2^{\rm anom})]$,
\begin{equation} \label{eq:VOAsp2mod}
    M^{(u)}_{(0,m)} \oplus M^{(u)}_{(1,m)} \qquad \text{with} \qquad m = 0,2,\ldots, 2u-2 ~.
\end{equation}
The characters of these modules are given by,
\begin{equation} \label{eq:modcharsu2anom}
    \chi_{m}(q,z) \coloneq \chi_{(0,m)}(q,z) + \chi_{(1,m)}(q,z) ~,
\end{equation}
where the characters of the admissible modules $M^{(u)}_{(n,m)}$ have the following closed-form expressions (see also \cite{Grover:2022jrc}),
\begin{equation}
    \chi_{(n,m)}(q,z) = \frac{\Theta_{2u(n+1)-3m, 6u}(\tau, z/2u) - \Theta_{-2u(n+1)-3m, 6u}(\tau, z/2u)}{\Theta_{1,2}(\tau,z) - \Theta_{-1,2}(\tau,z)} ~.
\end{equation}
Here $q = e^{2\pi i\tau}$ and
\begin{equation}
    \Theta_{n,m}(\tau,z) = \sum_{r \in \mathbb{Z} + (n/2m)} q^{mr^2} e^{2\pi i z mr} ~.
\end{equation}
For $m\neq0$, the affine characters generally have a pole at $z=0$. The sum in \eqref{eq:modcharsu2anom} does not, by itself, remove this pole and its unflavoured limit is hence ill-defined. To construct regular combinations, we use the symmetry,
\begin{equation}
    \chi_{(n,m)}(q,z) = -\chi_{(1-n, 2u-m)}(q,-z) ~.
\end{equation}
It follows that $\chi_{(1,m)}(q,z)=-\chi_{(0,2u-m)}(q,-z)$, leading to equal residues at $z=0$. This implies that their difference must be formed before taking the unflavoured limit. Together with the vacuum character, this gives,\footnote{The remaining even values $m=u+1,u+3,\dots,2u-2$ give the same expressions as in \eqref{eq:modcharsu2anomunfl}, up to signs. The vacuum character $m=0$ is already regular and is treated separately.}
\begin{equation} \label{eq:modcharsu2anomunfl}
    \chi_{m}(q) = \lim_{z\to0}\left[\chi_{m}(q,z) - \chi_{2u-m}(q,z)\right] \qquad \text{with} \qquad m = 2,4,\ldots, u-1 ~.
\end{equation}
This shows that there are $(u+1)/2$ well-defined linear combinations of characters of modules of the VOA $\mathbb{V}[D_u(\sp_2^{\rm anom})] \cong V_{-2+\frac{3}{2u}}(\mathfrak{sl}_2) \oplus L_{-2+\frac{3}{2u}}(\mathfrak{sl}_2, \varpi_1)$ in the unflavoured limit. To establish their closure under the modular action of $\Gamma^0(2)$, we first note that the modular transformations of the flavoured characters $\chi_{(n,m)}(q,z)$ are given by,
\begin{equation}
\begin{split}
    &T.\chi_{(n,m)}(q,z) = e^{2\pi i (h_{(n,m)} - c/24)} \chi_{(n,m)}(q,z)~,\\
    &S.\chi_{(n,m)}(q,z) = e^{\frac{\pi i k z^2}{2 \tau}} \sum_{n'=0}^1 \sum_{m'=0}^{2u-1} \mathcal{S}_{(n,m),(n',m')} \chi_{(n',m')}(q,z)~,
\end{split}
\end{equation}
where $c = 3-4u$ is the central charge, and
\begin{equation}
    \mathcal{S}_{(n,m),(n',m')} = \frac{(-1)^{m(n'+1) + m'(n+1)}}{\sqrt{3 u}} e^{-\frac{3\pi i m m'}{2u}} \textrm{sin} \left( \frac{2\pi u(n+1)(n'+1)}{3} \right).
\end{equation}
As a result of these modular transformations, it follows that the action of $T^2$ and $STS$ (which generate $\Gamma^0(2)$) on the flavoured linear combination of characters in \eqref{eq:modcharsu2anomunfl} is given by\footnote{A technical point worth mentioning is that these explicit modular transformation equations (in particular the restriction of the summand to $m'$ even in the $STS$ modular transformation, crucial for establishing closure under $\Gamma^0(2)$) follow from the following symmetry properties of the modular $\mathcal{S}$ matrix,
\begin{equation*}
    \mathcal{S}_{(0,m),(n',m')} = (-1)^{m'+1} \mathcal{S}_{(1,m),(n',m')}, \qquad \mathcal{S}_{(n,m),(0,m')} = (-1)^{m+1} \mathcal{S}_{(n,m),(1,m')}~.
\end{equation*}},
\begin{equation}
\begin{split}
    T^2.(\chi_{m}(q,z) - \chi_{2u-m}(q,z)) &= -ie^{\frac{i\pi(2u-3m)^2}{6u}}(\chi_{m}(q,z) - \chi_{2u-m}(q,z))~, \\ 
    (STS).(\chi_{m}(q,z) - \chi_{2u-m}(q,z)) &= e^{\frac{i\pi k z^2}{2(\tau-1)}} \Big(A_{m,0} \chi_0(q,z) + \\ & \frac{1}{2}\sum_{\substack{m'=2, \\ m' \textrm{even}}}^{u-1} (A_{m,m'} - A_{m,2u-m'})(\chi_{m'}(q,z) - \chi_{2u-m'}(q,z))\Big)~,
\end{split}
\end{equation}
where,
\begin{equation}
\begin{split}
    A_{m,m'} = 2\left(1+(-1)^{m+m'}\right) \sum_{\substack{m''=1, \\ m'' \ \textrm{odd}}}^{2u-1} &\left(\left( \mathcal{S}_{(0,m),(0,m'')} - \mathcal{S}_{(0,2u-m),(0,m'')} \right) \right. \\ &\left. \times e^{2\pi i (h_{(0,m'')} - c/24)} \mathcal{S}_{(0,m''),(0,m')}\right)~. 
\end{split}
\end{equation}
Consequently, taking the unflavoured limit $z \to 0$ on the modular transformation equations established above, it follows that span$_{\mathbb{C}} \{\chi_0(q), \chi_2(q), \ldots, \chi_{u-1}(q) \}$ is closed under the action of the modular group $\Gamma^0(2)$, and hence, the minimal twisted MLDE order is bounded above by $(u+1)/2$. According to Conjecture \ref{conj2}, this bound is saturated precisely when $u$ is a prime power; when $u$ has more than one distinct prime divisor, the cyclic span generated by the vacuum character is smaller.

We now turn to the coset representatives, modular orbits, and minimal MLDEs for the general $D_u(\mathfrak{sp}_{2N}^{\rm anom})$ family.

\subsubsection*{Coset representatives and VVMFs for $D_u(\sp^{\rm anom}_{2N})$ theories}

As for the $D_u(\gf)$ theories, the full VVMF containing the Schur index of $D_u(\mathfrak{sp}_{2N}^{\rm anom})$ theories can be determined from the coset representatives of $\Gamma_0(u) \cap \Gamma^0(2)$ in $\Gamma^0(2)$. To simplify their explicit form, we restrict to prime $u$. The $u+1$ representatives in this case differ from those in \eqref{uprimecosetreps}, since all the non-identity representatives in that equation lie outside $\Gamma^0(2)$. A convenient choice of right coset representatives is, 
\begin{equation} \label{cosetrepstwistA2N}
    \{\textbf{1}, TST^u, ST^{-1}S, ST^{-2}S, \dots, ST^{-(u-1)}S \} ~.
\end{equation}
Using suitable modular transformations to simplify the resulting components, as in \eqref{eq:VVMFcompsimp}, we obtain the full VVMF up to constant normalisations. Its components can be written explicitly as\footnote{This follows from applying the representatives in \eqref{cosetrepstwistA2N} to the Schur index in \eqref{twistA2N}. Using B\'ezout's lemma to construct modular transformations simplifying the Dedekind $\eta$-functions, we obtain \eqref{vvmftwA2N} with all components manifestly free of logarithmic terms.}
\begin{equation} \label{vvmftwA2N}
\begin{split}
    \widehat\chi_{D_u(\sp_{2N}^{\rm anom})} &= \left\{ \left(\frac{\eta(u\tau)}{\eta(\tau)} \right)^{N(2N+1)} \left(\frac{\eta(u\tau)}{\eta(u\tau/2)}\right)^{2N}  \right\} \\
    &\qquad\quad \cup \;\left\{ \left(\frac{\eta(\frac{\tau-l}{u})}{\eta(\tau)} \right)^{N(2N+1)} \left(\frac{\eta(\frac{\tau-l}{u})}{\eta(\frac{\tau-l'}{2u})}\right)^{2N} \;:\; l=0,1,\dots,u-1 \right\} ~,
\end{split}
\end{equation}
where
\begin{equation}
    l' = \begin{cases}
        l &\text{, if} \quad l \in 2 \mathbb{Z}_{\geqslant 0} ~, \\
        l - u \quad &\text{, if} \quad l \in 2 \mathbb{Z}_{\geqslant 0} + 1 ~.
    \end{cases}
\end{equation}

The functions in \eqref{vvmftwA2N} form a weight-zero VVMF for $\Gamma^0(2)$. The absence of logarithmic terms follows directly from these explicit modular images. This is expected since all ordinary modules of Drinfel'd--Sokolov reduction of admissible level affine vertex algebras are non-logarithmic \cite{Arakawa:2021ogm}. The components of this VVMF span the solution space of the minimal twisted MLDE satisfied by the Schur index.

\subsubsection*{VVMF and MLDEs for $D_3(\sp_{2N}^{\rm anom})$}

As an explicit application, consider the family of theories $D_3(\mathfrak{sp}_{2N}^{\rm anom})$ with $3\nmid(2N+1)$. Using the quasiperiodicity of the Dedekind $\eta$-function $\eta(\tau+1)=e^{i\pi/12}\eta(\tau)$, we find that the full VVMF in \eqref{vvmftwA2N} simplifies to
\begin{equation} \label{vvmftwA2Nueq3}
\begin{split}
\widehat\chi_{D_3(\sp_{2N}^{\rm anom})} &= \left\{\left(\frac{\eta(3\tau)}{\eta(\tau)} \right)^{N(2N+1)} \left(\frac{\eta(3\tau)}{\eta(3\tau/2)}\right)^{2N}, \left(\frac{\eta(\frac{\tau}{3})}{\eta(\tau)} \right)^{N(2N+1)} \left(\frac{\eta(\frac{\tau}{3})}{\eta(\frac{\tau}{6})}\right)^{2N} , \right. \\ & \left. \qquad \left(\frac{\eta(\frac{\tau+4}{3})}{\eta(\tau)} \right)^{N(2N+1)} \left(\frac{\eta(\frac{\tau+4}{3})}{\eta(\frac{\tau+4}{6})}\right)^{2N} , \left(\frac{\eta(\frac{\tau+2}{3})}{\eta(\tau)} \right)^{N(2N+1)} \left(\frac{\eta(\frac{\tau+2}{3})}{\eta(\frac{\tau+2}{6})}\right)^{2N}  \right\} ~.
\end{split}
\end{equation}
For admissible values of $N$ with $2<N\leqslant50$, we find that the four components in \eqref{vvmftwA2Nueq3} are linearly independent. In these cases, the cyclic modular span therefore has dimension four, and the minimal twisted MLDE has order four. We find the following general form for the corresponding MLDO 
\begin{equation} \label{MLDEtwA2Nueq3}
\begin{split}
    \mathcal{D}_{D_3(\sp_{2N}^{\rm anom})} &= D^{4} - \frac{N}{6} \Theta_{0,1} D^{3} + \left( a_1(N) \Theta_{0,2} + a_2(N) \Theta_{1,1} \right)D^{2} \\  &+ (b_1(N) \Theta_{0,3} + b_2(N) \Theta_{1,2}) D^{1} + c_1(N) \Theta_{0,4} + c_2(N) \Theta_{1,3} + c_3(N) \Theta_{2,2} ~.
\end{split}
\end{equation}
Here, the coefficients $a_i(N), b_i(N), c_i(N)$ are given by the closed-form expressions, 
\begin{equation}
\begin{split}
    &a_1(N) = -\frac{1}{6} - \frac{1}{864} N (7 + 4 N) (-12 + N + 4 N^2) ~, \\
    &a_2(N) =  \frac{1}{8} + \frac{1}{864} N (4 + N) (-33 + 8 N (1 + N)) ~, \\ 
    &b_1(N) =  -\frac{N (1 + 4 N) (144 + N (11 + 8 N) (-36 + N + 4 N^2))}{93312} ~, \\
    &b_2(N) = \frac{-216 - 144 N + 540 N^2 - 599 N^3 - 576 N^4 + 96 N^5 + 64 N^6}{31104} ~, \\
    &c_1(N) = -\frac{N^2 (4 + N) (-15 + 4 N) (1 + 4 N) (5 + 4 N) (-12 + N + 
    4 N^2)}{8957952} ~, \\
    &c_2(N) = \frac{N (9720 - 5004 N - 4824 N^2 + 9385 N^3 + 1112 N^4 - 2952 N^5 - 
   320 N^6 + 128 N^7)}{2239488} ~, \\
    &c_3(N) = -\frac{N (12960 - 10944 N - 11304 N^2 + 13525 N^3 + 3296 N^4 - 3264 N^5 - 
    512 N^6 + 128 N^7)}{2985984} ~.
\end{split}
\end{equation} 

When $N=2$, this theory is the simplest interacting example in the twisted $A_{2N}$ family in \cite{Beem:2026peg}, or equivalently the ${\rm AD}(\mathfrak c_2)$ theory discussed in \cite{Kaidi:2021tgr}. In this case, we find a single independent linear relation between the four VVMF components. It can be expressed as the following non-trivial identity for $q$-Pochhammers
\begin{equation} \label{ueq3reltwist}
    -243 \, q^8 \frac{(q^{18};q^{18})^{14}_\infty}{(q^{9};q^{9})^{4}_\infty} + \sum_{i=1}^3 \omega_3 ^{i-1} \frac{(\omega_3 ^{2i-2} q^{2};\omega_3 ^{2i-2} q^{2})^{14}_\infty}{(\omega_3 ^{i-1} q;\omega_3 ^{i-1} q)^{4}_\infty} = 0 ~.
\end{equation}
This identity can be proved in a manner analogous to \eqref{relationueq3Neq2}. As in the non-anomalous examples, the reduction in the minimal MLDE order is therefore encoded by a non-trivial identity between $q$-Pochhammer symbols, or equivalently Dedekind $\eta$-functions. The minimal twisted MLDE satisfied by the Schur index of $D_3(\mathfrak{sp}_4^{\rm anom})$ has order three, with MLDO
\begin{equation}
    \mathcal{D}_{D_3(\mathfrak{sp}^{\text{anom}}_{4})} = D^{3} - \frac{1}{4} \Theta_{0,1} D^{2} + \left( \frac{19}{48} \Theta_{1,1} - \frac{7}{16} \Theta_{0,2} \right)D^{1} + \frac{13}{576} (\Theta_{1,2} - \Theta_{0,3}) ~.
\end{equation}

The same analysis can also be carried out for the $D_5(\mathfrak{sp}^{\text{anom}}_{2N})$ family of generalised Argyres--Douglas SCFTs, and we again find that for $N > 2$, there are no relations between the six components of the VVMF constructed using the coset representatives in \eqref{cosetrepstwistA2N} with $u = 5$ (we have checked this up to $N = 500$). When $N = 1$, the $D_5(\mathfrak{sp}^{\text{anom}}_{2})$ theory is precisely the rank-two $H_0$ theory, and we find three linearly independent relations between the VVMF components. This is again verified by an explicit MLDE computation: we find the minimal MLDE satisfied by the Schur index of the rank-two $H_0$ theory has order three, with the corresponding MLDO given by, 
\begin{equation}
    \mathcal{D}_{D_5(\mathfrak{sp}^{\text{anom}}_{2})} = D^{3} - \frac{1}{8} \Theta_{0,1} D^{2} + \left( \frac{1723}{14400} \Theta_{1,1} - \frac{1961}{14400} \Theta_{0,2} \right)D^{1} - \frac{221}{115200} \Theta_{1,2} + \frac{187}{345600} \Theta_{0,3} ~.
\end{equation}


\acknowledgments

The authors thank Pieter Bomans, Siqi Chen, and Andy Neitzke for discussions related to this work. The authors acknowledge the use of \texttt{ChatGPT} and \texttt{Claude} for fixing typographical errors and checking citations in the final stages of the project. The work of CB was supported in part by ERC Consolidator Grant \#864828 ``Algebraic Foundations of Supersymmetric Quantum Field Theory'' (SCFTAlg), and by the STFC consolidated grant ST/X000761/1. CB also gratefully acknowledges the support of the J. Robert Oppenheimer Visiting Professor Endowment at the Institute for Advanced Study. HK is supported by the Clarendon Fund Scholarship and the Eddie Dinshaw Scholarship at Balliol College. PS is partially supported by the INFN.



\appendix
\section{Congruence subgroups, modular forms, and MLDEs} \label{app_A:modfns}
In this appendix, we review some important modular functions, congruence subgroups and modular linear differential equations (MLDEs). Consider the modular parameter $\tau$ to take values in the upper half plane. Throughout this work, we take the modular group to be $\Gamma \coloneq \textrm{SL}(2,\mathbb{Z})$, and regard all congruence subgroups as subgroups thereof. For the weight-zero unflavoured characters considered in this paper, the modular action factors through the projective modular group PSL$(2,\mathbb{Z})$. The modular group $\Gamma$ acts on the upper half plane via M\"obius transformations
\begin{equation}
    \gamma = \begin{pmatrix}
        a & b \\ c & d
    \end{pmatrix} \in \Gamma \;,\quad \tau \to \gamma \tau = \frac{a \tau+b}{c \tau + d} ~.
\end{equation}
The modular group is generated by two elements 
\begin{equation}
    S = \begin{pmatrix}
        0 & -1 \\ 1 & 0
    \end{pmatrix} \;, \quad T = \begin{pmatrix}
        1 & 1 \\ 0 & 1
    \end{pmatrix} ~.
\end{equation}
For $f$ a holomorphic function on the upper half plane and an integer $k$, the weight-$k$ (right) slash action is defined as,
\begin{equation}
    f\vert_k\gamma \coloneq (c\tau+d)^{-k} f(\gamma\tau) ~.
\end{equation}

The principal congruence subgroup $\Gamma(u)$ is the finite-index subgroup of $\Gamma$ defined by, 
\begin{equation}
    \Gamma(u) = \left\{ \begin{pmatrix}
        a & b \\ c & d
    \end{pmatrix} \in \Gamma : a, d =1~\text{mod}~u, \qquad b,c = 0~\text{mod}~u \right\}
\end{equation}
Any subgroup $H$ of $\Gamma$ that contains $\Gamma(u)$ for some $u$ is called a congruence subgroup. The congruence subgroups relevant for our purposes are the $\Gamma_0(u)$ and $\Gamma^0(2)$ congruence subgroups defined by, 
\begin{equation}
\begin{split}
    &\Gamma_0(u) = \left\{ \begin{pmatrix}
        a & b \\ c & d
    \end{pmatrix} \in \Gamma : c = 0~\text{mod}~u \right\} \\ 
    &\Gamma^0(2) = \left\{ \begin{pmatrix}
        a & b \\ c & d
    \end{pmatrix} \in \Gamma : b = 0~\text{mod}~2 \right\}
\end{split}
\end{equation}

A modular form $\phi$ of weight $k$ on $\Gamma' \subset \Gamma$ is a function holomorphic on the upper half plane and at every cusp that transforms under a modular transformation as,
\begin{equation}
    \phi(\tau) \xrightarrow{\gamma \in \Gamma'} \phi(\gamma \tau) = (c \tau + d)^k \phi(\tau) ~.
\end{equation}
More generally, in terms of the right slash action, a modular form of even weight $k$ satisfies,
\begin{equation}
    \phi\vert_k\gamma = \nu(\gamma) \phi ~.
\end{equation}
where $\nu:\Gamma'\to\mathbb C^*$ is a character of $\Gamma'$. Unless otherwise specified, we take the multiplier to be trivial. Invariance under $T$ for $\Gamma' = \Gamma$, and under $T^2$ for $\Gamma' = \Gamma^0(2)$ implies that the modular form $\phi$ has a Fourier expansion given by,
\begin{equation}
\begin{split}
    &\phi(\tau) = \sum_{n=0}^\infty a_n q^n, \qquad \text{when} \qquad \Gamma' = \Gamma \\
    &\phi(\tau) = \sum_{n=0}^\infty a_n q^{n/2}, \qquad \text{when} \qquad \Gamma' = \Gamma^0(2)
\end{split}
\end{equation}
with $q = e^{2\pi i\tau}$.

A particularly important modular function for our purposes is the Dedekind $\eta$-function, which is defined by, 
\begin{equation}\label{eq:DEta}
    \eta(\tau) = q^{\frac{1}{24}} \prod_{n=1}^\infty (1 - q^n)
\end{equation}
Under modular transformations, the $\eta$-function transforms as a modular form of weight 1/2, along with a phase that depends on the specific modular transformation.  

Yet another important function that appears in the study of characters of admissible level affine Kac-Moody algebras and their quantum Drinfel'd--Sokolov reductions is the Jacobi $\vartheta$ function, which can be defined by the series representation, 
\begin{equation}
    \vartheta(\tau,z) = 1 + 2\sum_{n=1}^\infty q^{n^2/2} \text{cos}(2\pi n z)
\end{equation}
The auxiliary $\vartheta$ functions are specialisations of the Jacobi $\vartheta$ function to specific arguments, and are defined by, 
\begin{equation}
\begin{split}
    &\vartheta_{00}(\tau,z) = \vartheta(\tau,z), \qquad \vartheta_{10}(\tau,z) = e^{i\pi\tau/4 + i\pi z} \vartheta\left(\tau,z+\frac{\tau}{2} \right) \\ &\vartheta_{01}(\tau,z) = \vartheta\left(\tau,z+\frac{1}{2}\right), \qquad \vartheta_{11}(\tau,z) = e^{\frac{i\pi\tau}{4} + i\pi \left(z+\frac{1}{2}\right)} \vartheta\left(\tau,z+\frac{\tau}{2} + \frac{1}{2}\right)
\end{split}
\end{equation}
It is relevant to mention the product representations for all the Jacobi $\vartheta$ functions, 
\begin{equation} \label{prodrepstheta}
\begin{split}
    &\vartheta_{00}(\tau,z) = \prod_{m = 1}^\infty (1 - q^{m})(1 + 2 \text{cos}(2 \pi z) q^{m-\frac{1}{2}} + q^{2 m-1}) \\
    &\vartheta_{01}(\tau,z) = \prod_{m = 1}^\infty (1 - q^{m})(1 - 2 \text{cos}(2 \pi z) q^{m-\frac{1}{2}} + q^{2 m-1}) \\
    &\vartheta_{10}(\tau,z) = 2 q^{1/8} \text{cos}(\pi z)\prod_{m = 1}^\infty (1 - q^{m})(1 + 2 \text{cos}(2 \pi z) q^m + q^{2m}) \\
    &\vartheta_{11}(\tau, z) = -2 q^{1/8} \text{sin}(\pi z) \prod_{m=1}^\infty (1-q^{m})(1-2 \text{cos}(2 \pi z) q^m + q^{2m}) \\ &\qquad \qquad = i q^{1/8} e^{\pi iz} \prod_{m=1}^\infty (1-q^{m})(1 - e^{2 \pi i z} q^m)(1 - e^{-2 \pi i z} q^{m-1})
\end{split}
\end{equation}
The Jacobi $\vartheta$ functions satisfy the well-known quartic identity, 
\begin{equation} \label{identities}
    \vartheta_{01}(\tau,0)^4 + \vartheta_{10}(\tau,0)^4 = \vartheta_{00}(\tau,0)^4
\end{equation}

Due to their appearance in the vacuum module character in \eqref{flavorvacchar} of boundary admissible affine Kac-Moody algebras, it is relevant to note how the Dedekind $\eta$ function $\eta(u\tau)$ and the Jacobi $\vartheta_{11}(u\tau,z)$ transform under the congruence subgroup $\Gamma_0(u)$. 

The space of all modular forms of weight $k$ on $\Gamma'$ is denoted by $M_k(\Gamma')$ and the ring of all modular forms over $\Gamma' = \Gamma$ is freely generated (over $\mathbb{C}$) by the weight four and the weight six Eisenstein series $E_4(\tau)$ and $E_6(\tau)$. The Eisenstein series $E_{2k}(\tau)$ for any $k \geqslant 2$ is a weight $2k$ modular form defined by the $q$-series, 
\begin{equation}
    E_{2k}(\tau) = -\frac{B_{2k}}{(2k)!} + \frac{2}{(2k-1)!} \sum_{n=1}^\infty \frac{n^{2k-1} q^n}{1-q^n}
\end{equation}
where $B_{2k}$ is the $2k^{\rm th}$ Bernoulli number. Similarly, the ring of modular forms over $\Gamma^0(2)$ is generated by symmetric combinations of fourth powers of the Jacobi theta functions $\vartheta_{00}(\tau,0)^4$ and $\vartheta_{10}(\tau,0)^4$ over $\mathbb{C}$. These are equivalently written as $\theta_3(q)^4$ and $\theta_2(q)^4$, respectively. The modular forms of weight $2k$ over $\Gamma^0(2)$ are spanned by,
\begin{equation}
    \Theta_{r,s}(\tau) = \vartheta_{10}(\tau,0)^{4r} \vartheta_{00}(\tau,0)^{4s} + \vartheta_{10}(\tau,0)^{4s} \vartheta_{00}(\tau,0)^{4r}
\end{equation}
such that $r+s = k$. 

Since taking ordinary derivatives does not map modular forms to modular forms, one can define a modified derivative operator, called the Ramanujan--Serre derivative, that shifts the modular weight by two,
\begin{equation}
\begin{split}
    \partial_{(k)} : M_k(\Gamma') &\longrightarrow M_{k+2}(\Gamma') \\ f &\mapsto q(\partial_qf) + k E_2(\tau) f~.
\end{split}
\end{equation}
Using the Ramanujan--Serre derivative, one can define an $n^{\rm th}$ order modular differential operator that acts on objects of modular weight $k$,
\begin{equation}
    \mathcal D_{(k)}^{n}\, f(q) \coloneq \partial_{(2n-2+k)} \circ \ldots \circ \partial_{(k+2)} \circ \partial_{(k)} f(q) ~.
\end{equation}
Due to the iterated derivatives, the $n^{\rm th}$ order Ramanujan derivative on a modular form of weight $k$ transforms with modular weight $2n+k$. It is also easy to show that the following property holds true,
\begin{equation}\label{eq:RSDer_property}
    \mathcal D^n_{(k)}\left( f\vert_k\gamma \right) = \left( \mathcal D^n_{(k)} f \right)\Big\vert_{2n+k} \gamma ~.
\end{equation}
When we consider the action of the Ramanujan–-Serre derivative on a weight zero modular function we will omit the explicit subscript and write $\mathcal D^n\equiv \mathcal D_{(0)}^n$.
\section{Nilpotency index for $D_2(\mathfrak{sl}_N)$ Argyres--Douglas SCFTs} \label{app:nilpotency}
In this appendix, we compute the nilpotency index for the $D_2(\mathfrak{sl}_N)$ theories, where $N$ is odd (for other examples of nilpotency index computations, see \cite{Deb:2025cqr}). It is known that the maximal ideal of the universal affine Kac--Moody algebra $V^k(\gf)$ is generated (as a $\hat{\gf}$-module) by a single singular vector, say $v_\lambda$, with $\lambda$ being the highest weight of the corresponding $\gf$-representation. Consequently, the associated scheme of the VOA $V_k(\mathfrak{g})$ can be determined once the image of the singular vector $v_\lambda$ is known in the Zhu $C_2$ algebra $R_V$. Let us denote this image by $\bar{v}_\lambda$. Hence, 
\begin{equation}
    R_V = S \gf/\langle U(\gf).\bar{v}_\lambda\rangle~,
\end{equation}
where $S\gf$ denotes the symmetric algebra of the Lie algebra $\gf$. 

In the present case of interest, we have $\gf = \mathfrak{sl}_N$ and $k = -N + \frac{N}{2}$. It can be shown that in this case, the image of the singular vector $\bar{v}_\lambda$ is a component of the adjoint representation of $\mathfrak{sl}_N$ (with $\lambda$ being the highest root $\theta$), and has conformal level two \cite{Kac:1988qc}. Since there is a unique adjoint inside $\text{Sym}^{2}(\mathfrak{sl}_N)$, the corresponding $\gf$-representation is given by,
\begin{equation}
    U(\mathfrak{sl}_N).\bar{v}_\theta = j^2 - \frac{1}{N} \text{tr}(j^2) \textbf{1}~,
\end{equation}
where $j \in \gf$. Hence, in this case, the Zhu $C_2$ algebra can be precisely determined to be,
\begin{equation}
    R_V = \frac{\mathbb{C}[j_1, j_2, \ldots, j_{N^2-1}]}{\left\langle j^2 - \frac{1}{N} \text{tr}(j^2)\textbf{1} \right\rangle}~,
\end{equation}
where $j = \sum_{a=1}^{N^2-1}j_a T^a$ with $T^a$ being the generators of $\mathfrak{sl}_N$. Since the stress tensor is given by $T \coloneq \text{tr}(j^2)$ (up to an overall normalisation), the nilpotency index is the smallest power $\mathfrak{n}$ of tr$(j^2)$ such that $\left(\text{tr}(j^2)\right)^\mathfrak{n} = 0$ in $R_V$. To find this, let us first note that in $R_V$, one has,
\begin{equation}
    \text{tr}(j^{2m}) = N^{1-m}T^m, \qquad \text{and} \qquad \text{tr}(j^{2m-1}) = 0~,
\end{equation}
for $m \in \mathbb{Z}_{\geqslant 1}$. Using elementary identities for determinants, one then finds that,
\begin{equation}
\begin{split}
    \text{det}(1+tj) &= \text{exp}\left[- \sum_{k = 1}^{\infty} \frac{N^{1-k}}{2k} t^{2k} T^k \right] \\ &= \left(1- \frac{t^2T}{N} \right)^{N/2}~.
\end{split}
\end{equation}
Since $j \in \mathfrak{sl}_N$, the left-hand side is a polynomial in $t$ of degree at most $N$. This implies that $T^{\frac{N+1}{2}} = 0$, and hence the nilpotency index obeys the inequality,
\begin{equation}
    \mathfrak{n} \leqslant \frac{N+1}{2}~.
\end{equation}
To prove that $T^{\frac{N-1}{2}} \neq 0$, we instead work in a quotient of the Zhu $C_2$ algebra and prove that $T^{\frac{N-1}{2}} \neq 0$ in that quotient. To this end, we define the following algebra by quotienting $R_V$ by the ideal generated by vectors of nonzero charge,\footnote{This algebra is also relevant for discussing modular properties of the flavoured Schur index, see \cite{Arakawa:2026nvd} for more details.}
\begin{equation}
    R_V^{\mathfrak{h}} = \frac{\mathbb{C}[j_1, j_2, \ldots, j_{N}]}{\left\langle j_2^2 - j_1^2, j_3^2 - j_1^2, \ldots, j_{N}^2 - j_1^2, \sum_{k=1}^{N} j_k \right\rangle}~.
\end{equation}
This algebra is the quotient of a polynomial ring in $N$ variables by an ideal generated by $N$ relations. Since $N$ is odd, the common zero locus of these $N$ relations is precisely the origin $j_i = 0$ for $i = 1,2,\ldots, N$, implying that the algebra is a complete intersection. Therefore, its Hilbert series is given by,
\begin{equation}
    \text{HS}(t) = \prod_{i=1}^{N-1} \frac{(1-t^2)}{(1-t)} = (1+t)^{N-1}~.
\end{equation}
This implies that there is a unique (up to an overall $\mathbb{C}$-number) homogeneous polynomial of degree $N-1$ in $R_V^{\mathfrak{h}}$, or equivalently, a unique element in $R_V^{\mathfrak{h}}$ that has conformal weight equal to $N-1$. It follows from the work of \cite{StorchScheja+1975+174+190} that this highest degree element in $R_V^\mathfrak{h}$ is the Jacobian determinant $\left| \frac{\partial f_i}{\partial j_k} \right|$ where $f_1 = \sum_{k = 1}^N j_k$ and $f_i = j_i^2 - j_1^2$ for $i = 2,3,\ldots, N$. Using the relations $f_i = 0$ for $i = 1,2,\ldots, N$, it can be shown by direct computation that the Jacobian determinant is given by $\left(\sum_{k=1}^N j_k^2 \right)^{\frac{N-1}{2}}$, up to an overall non-zero constant. This leads to the result $T^{\frac{N-1}{2}} \neq 0$ in $R_V$. Hence, we find that the nilpotency index for the $D_2(\mathfrak{sl}_N)$ theories is given by,
\begin{equation}
    \mathfrak{n} = \frac{N+1}{2} = 1 + r_{D_2(\mathfrak{sl}_N)}~.
\end{equation}
Since the order of the minimal MLDE for the $D_2(\mathfrak{sl}_N)$ theories is $\leqslant 3$, and in particular, exactly equal to $3$ for all $N \geqslant 7$ and $N$ odd, this provides an interesting infinite family of examples where the inequality $\mathfrak{n} \leqslant \text{Ord(MLDE)}$ is violated. We expect similar results to hold for the entire $D_u(\gf)$ and $D_u(\sp_{2N}^{\textrm{anom}})$ families of Argyres--Douglas SCFTs as well.

\bibliographystyle{aux/JHEP}
\bibliography{aux/references}

@article{Maruyoshi:2023mnv,
    author = "Maruyoshi, Kazunobu and Nardoni, Emily and Song, Jaewon",
    title = "{Dualities of adjoint SQCD and supersymmetry enhancement}",
    eprint = "2306.08867",
    archivePrefix = "arXiv",
    primaryClass = "hep-th",
    doi = "10.1007/JHEP09(2023)082",
    journal = "JHEP",
    volume = "09",
    pages = "082",
    year = "2023"
}

@article{Xie:2021omd,
    author = "Xie, Dan and Yan, Wenbin",
    title = "{A study of $ \mathcal{N} $ = 1 SCFT derived from $ \mathcal{N} $ = 2 SCFT: index and chiral ring}",
    eprint = "2109.04090",
    archivePrefix = "arXiv",
    primaryClass = "hep-th",
    doi = "10.1007/JHEP03(2023)201",
    journal = "JHEP",
    volume = "03",
    pages = "201",
    year = "2023"
}

@article{Maruyoshi:2026tdd,
    author = "Maruyoshi, Kazunobu",
    title = "{Topological duality defect indices and modular units}",
    eprint = "2612.39422",
    archivePrefix = "arXiv",
    primaryClass = "hep-th",
    year = "2026"
}

@article{Mathur:1988na,
    author = "Mathur, Samir D. and Mukhi, Sunil and Sen, Ashoke",
    title = "{On the Classification of Rational Conformal Field Theories}",
    reportNumber = "TIFR/TH/88-39",
    doi = "10.1016/0370-2693(88)91765-0",
    journal = "Phys. Lett. B",
    volume = "213",
    pages = "303--308",
    year = "1988"
}

@article{knopp2009logarithmic,
  title={Logarithmic vector-valued modular forms},
  author={Knopp, Marvin and Mason, Geoffrey},
  journal={arXiv preprint arXiv:0910.3976},
  year={2009}
}

@misc{Singh:2027xxx,
    author = "Singh, Palash",
    year = "in preparation"
}

@article{Grover:2022jrc,
    author = "Grover, Sachin",
    title = "{Quasi-characters in $\widehat{su(2)}$ current algebra at fractional levels}",
    eprint = "2208.09037",
    archivePrefix = "arXiv",
    primaryClass = "hep-th",
    doi = "10.21468/SciPostPhysCore.6.4.068",
    journal = "SciPost Phys. Core",
    volume = "6",
    number = "4",
    pages = "068",
    year = "2023"
}

@article{kac2025modular,
  title={On modular invariance of quantum affine W-algebras},
  author={Kac, Victor G and Wakimoto, Minoru},
  journal={Communications in Mathematical Physics},
  volume={406},
  number={2},
  pages={44},
  year={2025},
  publisher={Springer}
}

@article{franc2016hypergeometric,
  title={Hypergeometric series, modular linear differential equations and vector-valued modular forms},
  author={Franc, Cameron and Mason, Geoffrey},
  journal={The Ramanujan Journal},
  volume={41},
  number={1},
  pages={233--267},
  year={2016},
  publisher={Springer}
}

@article{Beem:2018duj,
    author = "Beem, Christopher",
    title = "{Flavor Symmetries and Unitarity Bounds in ${\mathcal N}=2$ Superconformal Field Theories}",
    eprint = "1812.06099",
    archivePrefix = "arXiv",
    primaryClass = "hep-th",
    doi = "10.1103/PhysRevLett.122.241603",
    journal = "Phys. Rev. Lett.",
    volume = "122",
    number = "24",
    pages = "241603",
    year = "2019"
}

@article{Arakawa:2026nvd,
    author = "Arakawa, Tomoyuki and van Ekeren, Jethro and Li, Hao",
    title = "{Modular invariance of characters of quasi-lisse vertex algebras}",
    eprint = "2605.29921",
    archivePrefix = "arXiv",
    primaryClass = "math.QA",
    month = "5",
    year = "2026"
}

@article{StorchScheja+1975+174+190,
url = {https://doi.org/10.1515/crll.1975.278-279.174},
title = {Über Spurfunktionen bei vollständigen Durchschnitten.},
title = {},
author = {Uwe Storch and Günter Scheja},
pages = {174--190},
volume = {1975},
number = {278-279},
journal = {Journal für die reine und angewandte Mathematik},
doi = {doi:10.1515/crll.1975.278-279.174},
year = {1975},
lastchecked = {2026-09-09}
}

@article{ArabiArdehali:2025fad,
    author = "Arabi Ardehali, Arash and Beem, Christopher and Lemos, Madalena and Rastelli, Leonardo",
    title = "{Graded unitarity in the SCFT/VOA correspondence}",
    eprint = "2507.23781",
    archivePrefix = "arXiv",
    primaryClass = "hep-th",
    doi = "10.1007/JHEP06(2026)075",
    journal = "JHEP",
    volume = "06",
    pages = "075",
    year = "2026"
}

@article{Beem:2026lkq,
    author = "Beem, Christopher and Kulkarni, Harshal",
    title = "{Towards a classification of graded unitary $ {\mathcal{W}}_3 $ algebras}",
    eprint = "2602.15944",
    archivePrefix = "arXiv",
    primaryClass = "hep-th",
    doi = "10.1007/JHEP07(2026)083",
    journal = "JHEP",
    volume = "07",
    pages = "083",
    year = "2026"
}

@article{Kulkarni:2026qsk,
    author = "Kulkarni, Harshal",
    title = "{Graded unitarity constraints on simply-laced affine Kac--Moody algebras}",
    eprint = "2611.17403",
    archivePrefix = "arXiv",
    primaryClass = "hep-th",
    month = "11",
    year = "2026"
}

@article{Deb:2025cqr,
    author = "Deb, Anirudh and Meneghelli, Carlo and Rastelli, Leonardo",
    title = "{The Nilpotency Index for 4d $\mathcal{N}=2$ SCFTs}",
    eprint = "2503.05975",
    archivePrefix = "arXiv",
    primaryClass = "hep-th",
    reportNumber = "YITP-SB-2025-05",
    month = "3",
    year = "2025"
}

@article{Mukhi:1989bp,
    author = "Mukhi, Sunil and Panda, Sudhakar",
    title = "{Fractional Level Current Algebras and the Classification of Characters}",
    reportNumber = "TIFR/TH/89-64",
    doi = "10.1016/0550-3213(90)90632-N",
    journal = "Nucl. Phys. B",
    volume = "338",
    pages = "263--282",
    year = "1990"
}

@article{Jiang:2024baj,
    author = "Jiang, Hongliang",
    title = "{Modularity in Argyres-Douglas theories with a = c}",
    eprint = "2403.05323",
    archivePrefix = "arXiv",
    primaryClass = "hep-th",
    doi = "10.1007/JHEP06(2024)131",
    journal = "JHEP",
    volume = "06",
    pages = "131",
    year = "2024"
}

@article{nie2024connected,
  title={Connected fundamental domains for congruence subgroups},
  author={Nie, Zhaohu and Parent, C Xavier},
  journal={arXiv preprint arXiv:2411.17119},
  year={2024}
}

@article{Cordova:2015nma,
    author = "Cordova, Clay and Shao, Shu-Heng",
    title = "{Schur Indices, BPS Particles, and Argyres-Douglas Theories}",
    eprint = "1506.00265",
    archivePrefix = "arXiv",
    primaryClass = "hep-th",
    doi = "10.1007/JHEP01(2016)040",
    journal = "JHEP",
    volume = "01",
    pages = "040",
    year = "2016"
}

@article{Beem:2023ofp,
    author = "Beem, Christopher and Martone, Mario and Sacchi, Matteo and Singh, Palash and Stedman, Jake",
    title = "{Simplifying the type A Argyres-Douglas landscape}",
    eprint = "2311.12123",
    archivePrefix = "arXiv",
    primaryClass = "hep-th",
    doi = "10.1007/JHEP12(2025)144",
    journal = "JHEP",
    volume = "12",
    pages = "144",
    year = "2025"
}

@article{Beem:2026peg,
    author = "Beem, Christopher and Kulkarni, Harshal",
    title = "{Twisted $A_{2N}$ Argyres--Douglas theories: vertex algebras, Higgs branches, and double covers}",
    eprint = "2609.25212",
    archivePrefix = "arXiv",
    primaryClass = "hep-th",
    month = "9",
    year = "2026"
}

@article{Xie:2019yds,
    author = "Xie, Dan and Yan, Wenbin",
    title = "{W algebras, cosets and VOAs for 4d $ \mathcal{N} $ = 2 SCFTs from M5 branes}",
    eprint = "1902.02838",
    archivePrefix = "arXiv",
    primaryClass = "hep-th",
    doi = "10.1007/JHEP04(2021)076",
    journal = "JHEP",
    volume = "04",
    pages = "076",
    year = "2021"
}

@article{Arakawa:2010ni,
    author = "Arakawa, Tomoyuki",
    title = "{Associated varieties of modules over Kac-Moody algebras and C(2)-cofiniteness of W-algebras}",
    eprint = "1004.1554",
    archivePrefix = "arXiv",
    primaryClass = "math.QA",
    month = "4",
    year = "2010"
}

@article{Arakawa:2016hkg,
    author = "Arakawa, Tomoyuki and Kawasetsu, Kazuya",
    title = "{Quasi-lisse vertex algebras and modular linear differential equations}",
    eprint = "1610.05865",
    archivePrefix = "arXiv",
    primaryClass = "math.QA",
    month = "10",
    year = "2016"
}

@misc{kac2016remark,
      title={A remark on boundary level admissible representations}, 
      author={Victor G. Kac and Minoru Wakimoto},
      year={2016},
      eprint={1612.07423},
      archivePrefix={arXiv},
      primaryClass={math.RT}
}

@article{Kac:1988qc,
    author = "Kac, Victor G. and Wakimoto, Minoru",
    title = "{Modular invariant representations of infinite dimensional Lie algebras and superalgebras}",
    doi = "10.1073/pnas.85.14.4956",
    journal = "Proc. Nat. Acad. Sci.",
    volume = "85",
    pages = "4956--5960",
    year = "1988"
}

@article{Arakawa:2021ogm,
    author = "Arakawa, Tomoyuki and Van Ekeren, Jethro and Moreau, Anne",
    title = "{Singularities of nilpotent Slodowy slices and collapsing levels of W-algebras}",
    eprint = "2102.13462",
    archivePrefix = "arXiv",
    primaryClass = "math.RT",
    month = "2",
    year = "2021"
}

@article{Wang:2018gvb,
    author = "Wang, Yifan and Xie, Dan",
    title = "{Codimension-two defects and Argyres-Douglas theories from outer-automorphism twist in 6d $(2,0)$ theories}",
    eprint = "1805.08839",
    archivePrefix = "arXiv",
    primaryClass = "hep-th",
    reportNumber = "PUPT-2555",
    doi = "10.1103/PhysRevD.100.025001",
    journal = "Phys. Rev. D",
    volume = "100",
    number = "2",
    pages = "025001",
    year = "2019"
}

@article{Xie:2016evu,
    author = "Xie, Dan and Yan, Wenbin and Yau, Shing-Tung",
    title = "{Chiral algebra of the Argyres-Douglas theory from M5 branes}",
    eprint = "1604.02155",
    archivePrefix = "arXiv",
    primaryClass = "hep-th",
    doi = "10.1103/PhysRevD.103.065003",
    journal = "Phys. Rev. D",
    volume = "103",
    number = "6",
    pages = "065003",
    year = "2021"
}

@article{Kaidi:2021tgr,
    author = "Kaidi, Justin and Martone, Mario",
    title = "{A new rank-2 Argyres-Douglas theory}",
    eprint = "2104.13929",
    archivePrefix = "arXiv",
    primaryClass = "hep-th",
    month = "4",
    year = "2021"
}

@article{Xie:2012hs,
      author         = "Xie, Dan",
      title          = "{General Argyres-Douglas Theory}",
      journal        = "JHEP",
      volume         = "01",
      year           = "2013",
      pages          = "100",
      doi            = "10.1007/JHEP01(2013)100",
      eprint         = "1204.2270",
      archivePrefix  = "arXiv",
      primaryClass   = "hep-th",
      SLACcitation   = "%%CITATION = ARXIV:1204.2270;%%"
}

@article{Beem:2013sza,
      author         = "Beem, Christopher and Lemos, Madalena and Liendo, Pedro and Peelaers, Wolfger and Rastelli, Leonardo and van Rees, Balt C.",
      title          = "{Infinite Chiral Symmetry in Four Dimensions}",
      journal        = "Commun. Math. Phys.",
      volume         = "336",
      year           = "2015",
      number         = "3",
      pages          = "1359-1433",
      doi            = "10.1007/s00220-014-2272-x",
      eprint         = "1312.5344",
      archivePrefix  = "arXiv",
      primaryClass   = "hep-th",
      reportNumber   = "YITP-SB-13-45, CERN-PH-TH-2013-311, HU-EP-13-78",
      SLACcitation   = "%%CITATION = ARXIV:1312.5344;%%"
}

@article{Beem:2014rza,
      author         = "Beem, Christopher and Peelaers, Wolfger and Rastelli, Leonardo and van Rees, Balt C.",
      title          = "{Chiral algebras of class S}",
      journal        = "JHEP",
      volume         = "05",
      year           = "2015",
      pages          = "020",
      doi            = "10.1007/JHEP05(2015)020",
      eprint         = "1408.6522",
      archivePrefix  = "arXiv",
      primaryClass   = "hep-th",
      reportNumber   = "YITP-SB-14-30, CERN-PH-TH-2014-165",
      SLACcitation   = "%%CITATION = ARXIV:1408.6522;%%"
}

@article{Beem:2017ooy,
      author         = "Beem, Christopher and Rastelli, Leonardo",
      title          = "{Vertex operator algebras, Higgs branches, and modular differential equations}",
      journal        = "JHEP",
      volume         = "08",
      year           = "2018",
      pages          = "114",
      doi            = "10.1007/JHEP08(2018)114",
      eprint         = "1707.07679",
      archivePrefix  = "arXiv",
      primaryClass   = "hep-th",
      reportNumber   = "YITP-SB-17-27",
      SLACcitation   = "%%CITATION = ARXIV:1707.07679;%%"
}

@article{Gadde:2011uv,
      author         = "Gadde, Abhijit and Rastelli, Leonardo and Razamat, Shlomo S. and Yan, Wenbin",
      title          = "{Gauge Theories and Macdonald Polynomials}",
      journal        = "Commun. Math. Phys.",
      volume         = "319",
      year           = "2013",
      pages          = "147-193",
      doi            = "10.1007/s00220-012-1607-8",
      eprint         = "1110.3740",
      archivePrefix  = "arXiv",
      primaryClass   = "hep-th",
      reportNumber   = "YITP-SB-11-30",
      SLACcitation   = "%%CITATION = ARXIV:1110.3740;%%"
}

@article{Gadde:2011ik,
    author = "Gadde, Abhijit and Rastelli, Leonardo and Razamat, Shlomo S. and Yan, Wenbin",
    title = "{The 4d Superconformal Index from q-deformed 2d Yang-Mills}",
    eprint = "1104.3850",
    archivePrefix = "arXiv",
    primaryClass = "hep-th",
    reportNumber = "YITP-SB-11-13",
    doi = "10.1103/PhysRevLett.106.241602",
    journal = "Phys. Rev. Lett.",
    volume = "106",
    pages = "241602",
    year = "2011"
}

@article{Wang:2015mra,
    author = "Wang, Yifan and Xie, Dan",
    title = "{Classification of Argyres-Douglas theories from M5 branes}",
    eprint = "1509.00847",
    archivePrefix = "arXiv",
    primaryClass = "hep-th",
    reportNumber = "MIT-CTP-4711",
    doi = "10.1103/PhysRevD.94.065012",
    journal = "Phys. Rev. D",
    volume = "94",
    number = "6",
    pages = "065012",
    year = "2016"
}

@article{Kaidi:2022sng,
    author = "Kaidi, Justin and Martone, Mario and Rastelli, Leonardo and Weaver, Mitch",
    title = "{Needles in a haystack. An algorithmic approach to the classification of 4d $ \mathcal{N} $ = 2 SCFTs}",
    eprint = "2202.06959",
    archivePrefix = "arXiv",
    primaryClass = "hep-th",
    reportNumber = "YITP-SB-2022-02",
    doi = "10.1007/JHEP03(2022)210",
    journal = "JHEP",
    volume = "03",
    pages = "210",
    year = "2022"
}

@article{ArabiArdehali:2023bpq,
    author = "Arabi Ardehali, Arash and Martone, Mario and Rossell{\'o}, Mart{\'\i}",
    title = "{High-temperature expansion of the Schur index and modularity}",
    eprint = "2308.09738",
    archivePrefix = "arXiv",
    primaryClass = "hep-th",
    doi = "10.1007/JHEP02(2026)005",
    journal = "JHEP",
    volume = "02",
    pages = "005",
    year = "2026"
}

@article{Pan:2024bne,
    author = "Pan, Yiwen and Yang, Peihe",
    title = "{Modularity of the Schur index, modular differential equations, and high-temperature asymptotics}",
    eprint = "2403.12127",
    archivePrefix = "arXiv",
    primaryClass = "hep-th",
    doi = "10.1103/PhysRevD.110.065019",
    journal = "Phys. Rev. D",
    volume = "110",
    number = "6",
    pages = "065019",
    year = "2024"
}

@article{Beem:2021zvt,
    author = "Beem, Christopher and Razamat, Shlomo S. and Singh, Palash",
    title = "{Schur indices of class S and quasimodular forms}",
    eprint = "2112.10715",
    archivePrefix = "arXiv",
    primaryClass = "hep-th",
    doi = "10.1103/PhysRevD.105.085009",
    journal = "Phys. Rev. D",
    volume = "105",
    number = "8",
    pages = "085009",
    year = "2022"
}

@article{Pan:2021mrw,
    author = "Pan, Yiwen and Peelaers, Wolfger",
    title = "{Exact Schur index in closed form}",
    eprint = "2112.09705",
    archivePrefix = "arXiv",
    primaryClass = "hep-th",
    doi = "10.1103/PhysRevD.106.045017",
    journal = "Phys. Rev. D",
    volume = "106",
    number = "4",
    pages = "045017",
    year = "2022"
}

@article{Guo:2023mkn,
    author = "Guo, Zhaoting and Li, Yutong and Pan, Yiwen and Wang, Yufan",
    title = "{N=2 N=2 Schur index and line operators}",
    eprint = "2307.15650",
    archivePrefix = "arXiv",
    primaryClass = "hep-th",
    doi = "10.1103/PhysRevD.108.106002",
    journal = "Phys. Rev. D",
    volume = "108",
    number = "10",
    pages = "106002",
    year = "2023"
}

@article{Pan:2025vyu,
    author = "Pan, Yiwen and Yang, Peihe",
    title = "{Exact Schur index in closed form for non-Lagrangian theories}",
    eprint = "2509.20439",
    archivePrefix = "arXiv",
    primaryClass = "hep-th",
    doi = "10.1103/4n8q-cpmb",
    journal = "Phys. Rev. D",
    volume = "113",
    number = "4",
    pages = "045007",
    year = "2026"
}

@article{Li:2026bch,
    author = "Li, Yutong and Pan, Yiwen",
    title = "{Lagrangian Schur index and Bethe ansatz type formula}",
    eprint = "2608.15878",
    archivePrefix = "arXiv",
    primaryClass = "hep-th",
    month = "8",
    year = "2026"
}

@article{Song:2017oew,
    author = "Song, Jaewon and Xie, Dan and Yan, Wenbin",
    title = "{Vertex operator algebras of Argyres-Douglas theories from M5-branes}",
    eprint = "1706.01607",
    archivePrefix = "arXiv",
    primaryClass = "hep-th",
    reportNumber = "KIAS-P17032",
    doi = "10.1007/JHEP12(2017)123",
    journal = "JHEP",
    volume = "12",
    pages = "123",
    year = "2017"
}
\end{document}